\documentclass[referee,pdflatex,sn-nature]{sn-jnl}%

\usepackage{graphicx}%
\usepackage{multirow}%
\usepackage{amsmath,amssymb,amsfonts}%
\usepackage{amsthm}%
\usepackage{mathrsfs}%
\usepackage[title]{appendix}%
\usepackage{xcolor}%
\usepackage{textcomp}%
\usepackage{manyfoot}%
\usepackage{booktabs}%
\usepackage{algorithm}%
\usepackage{algorithmicx}%
\usepackage{algpseudocode}%
\usepackage{listings}%
\usepackage{mathtools}%
\usepackage{array}%
\usepackage{longtable}%

\theoremstyle{thmstyleone}%
\newtheorem{theorem}{Theorem}%

\theoremstyle{thmstyletwo}%
\newtheorem{remark}{Remark}%

\theoremstyle{thmstylethree}%
\newtheorem{definition}{Definition}%

\theoremstyle{thmstyleone}%
\newtheorem{maintheorem}{Theorem}%
\newtheorem{lemma}{Lemma}%
\newtheorem{prelimlemma}{Lemma}%
\newtheorem*{adaptedtheorem}{Stahl's convergence theorem}%

\theoremstyle{thmstyletwo}%

\theoremstyle{thmstylethree}%
\newtheorem{assumption}{Assumption}%

\newcommand{\R}{\mathbb R}
\newcommand{\C}{\mathbb C}
\newcommand{\Chat}{\widehat{\mathbb C}}

\newcommand{\caplog}{\operatorname{cap}}

\newcommand{\dd}{\mathrm d}
\newcommand{\herm}{\mathrm H}
\newcommand{\T}{\mathsf T}
\newcommand{\imag}{\mathrm i}
\newcommand{\loc}{\mathrm{loc}}

\newcommand{\proofstep}[2]{\par\smallskip\textit{Step #1: #2.}\hspace{0.5em}\ignorespaces}

\begin{document}
\addtocontents{toc}{\protect\setcounter{tocdepth}{-10}}%
\title{Unfolding complex time onto a Riemann surface to infer the fate of nonlinear dynamics}

\author[1]{\fnm{Wenhao} \sur{Wu}}\email{wenhaowuhust@hust.edu.cn}
\author*[1]{\fnm{Dan} \sur{Wu}}\email{danwuhust@hust.edu.cn}
\author[2]{\fnm{Bin} \sur{Wang}}\email{bwang@iso-ne.com}
\author*[1]{\fnm{Jiabing} \sur{Hu}}\email{j.hu@hust.edu.cn}

\affil[1]{\orgdiv{School of Electrical and Electronic Engineering},
    \orgname{Huazhong University of Science and Technology},
    \orgaddress{\city{Wuhan}, \country{China}}}

\affil[2]{\orgdiv{Advanced Technology Solutions},
    \orgname{ISO New England},
    \orgaddress{\city{Holyoke}, \state{MA}, \country{USA}}}

\abstract{%
Determining stability in nonlinear dynamical systems typically requires either time-consuming sequential integration or Lyapunov functions that are difficult to construct for general vector fields.
Here we present Riemann-Analytic Padé Inference of Dynamics (RAPID), a framework that circumvents both by inferring asymptotic fate directly from derivatives at the initial state.
RAPID first encodes attraction to a designated equilibrium in the terminal limit of an easy-to-construct scalar indicator.
To make this infinite-time limit accessible to local continuation, RAPID maps complex time onto a Riemann surface, compressing infinity to a finite boundary while relegating off-axis singularities to non-principal sheets.
On the resulting principal sheet, diagonal Padé approximants continue the indicator to the boundary, with proven convergence in capacity over infinite and finite horizons.
Benchmarks spanning diverse scientific domains, timescales, and dimensions validate both its accuracy in resolving attraction basins and its substantial graphics processing unit (GPU) speedups over commonly used off-the-shelf adaptive numerical integrators.
}

\maketitle

\section{Introduction}\label{sec1}
Determining whether a system can return to its original state after a disturbance is a universal problem across diverse fields of science and engineering~\cite{scheffer2009early}.
For example, a chemical reactor may settle back to its operating point or undergo thermal runaway~\cite{uppal1974dynamic}.
A power grid may regain or lose synchronous operation after a fault~\cite{menck2014dead,motter2013spontaneous}.
An immune system may hold a latent infection in check or allow it to rebound~\cite{conway2015post}.
A national economy may recover toward prosperity or sink into a poverty--disease trap~\cite{bonds2010poverty,ngonghala2014poverty}.
Mathematically, this asks whether the trajectory of a dynamical system originating from a perturbed initial state converges to the designated equilibrium~\cite{menck2013basin}.
For a locally Lipschitz vector field, the existence and uniqueness theorem guarantees that every initial state generates a unique trajectory~\cite{teschl2012ordinary}.
Its asymptotic fate is therefore completely determined by the initial state and the governing equations.
Nonlinear differential equations, however, generally admit no closed-form solutions.
Thus, several methodologies stemming from distinct underlying principles have been developed to address this challenge.

Time-domain numerical integration is the most commonly used method owing to its broad applicability and high fidelity~\cite{shampine1997matlab,hairer1996solving,utkarsh2024automated}.
Starting from a given initial state, it uses local velocity information from the vector field to accumulate infinitesimal segments of the trajectory step by step.
Thus, it is an inherently sequential process that fundamentally restricts parallelization along the time horizon~\cite{gander2007analysis}.
For some erratic systems, this numerical process must be carried out over a long period of time before finally revealing the system's asymptotic fate.

To overcome the drawbacks of numerical integration, Lyapunov's direct method serves as an ideal complement that is independent of system trajectories~\cite{lyapunov1992general}.
It recasts the stability problem geometrically in state space by constructing a Lyapunov function, an energy-like landscape whose value is non-increasing along system trajectories.
A critical threshold of the Lyapunov function is then identified so that the corresponding sublevel set provides an inner estimate of the basin of attraction~\cite{henrion2014convex,topcu2008local}.
Stability can thus be certified by comparing the function value at the initial state with this threshold.
However, this methodology suffers from the lack of universal constructions of appropriate Lyapunov functions for general nonlinear dynamical systems~\cite{henrion2014convex,chesi2009estimating}.
Even when a candidate function is available, identifying the largest sublevel set is still computationally demanding and yields conservative estimates~\cite{genesio1985estimation,chiang1988stability}.

With recent advances in machine learning, data-driven methods offer another route by treating stability assessment as a statistical learning problem~\cite{mauroy2016global,karniadakis2021physics,lusch2018deep,brunton2022modern}.
Typically, initial states are sampled across the state space and labeled according to their asymptotic behavior to train a predictive model that maps initial states to stability outcomes.
Once trained, the model enables fast inference for stability assessment.
However, the learned mapping captures statistical relationships in the sampled data rather than the underlying dynamical mechanisms, limiting the interpretability of its predictions~\cite{dawson2023safe}.
Moreover, changes in system parameters or governing equations often necessitate additional data generation and model retraining, limiting the transferability of such approaches.

These limitations raise a fundamental question: \emph{can the asymptotic fate of a nonlinear system be inferred directly from the governing equations at the initial state alone?}
A natural starting point is Taylor extrapolation, which represents the trajectory at the initial state as a locally convergent power series in time~\cite{corliss1982solving,barrio2011breaking,reinberger2022power}.
In principle, this representation can be evaluated at different time slots without propagating through intermediate states.
However, the radius of convergence of a Taylor series is restricted by the nearest singularity in the complex time plane~\cite{frisch1981intermittency,tabor1981analytic,rampf2022eye,heller2024space}, preventing the evaluation of the eventual fate as time goes to infinity.
To address this difficulty, rational approximations in the complex time domain offer a substantial improvement to Taylor series with the extra power of representing singularities in the denominators, allowing local time series to be continued beyond the Taylor series limit~\cite{baker1996pade}.
However, the domain of convergence of rational approximations depends on the structure of all complex singularities, particularly the distribution of branch points~\cite{stahl1997convergence}.
Since this structure is generally unknown a priori for general nonlinear dynamical systems, the improvement offered by plain rational approximations remains conditional~\cite{viswanath2010complex,costin2022uniformization}.

To address these challenges, our preliminary study invented a primitive approach, particularly for power engineering~\cite{wu2026beyond}.
In this paper, we substantially develop and formalize this idea into Riemann-Analytic Padé Inference of Dynamics (RAPID), a general framework that infers asymptotic fates of nonlinear dynamical systems from their initial states.
Specifically, RAPID encodes equilibrium attraction in an easy-to-construct scalar indicator and maps a benign region of the complex time domain onto the principal sheet of a Riemann surface to exclude the influence of singularities, which eventually enables the direct evaluation of asymptotic behavior accessible from local series.
In particular, we adopt Padé approximants as our specific rational approximation for the transformed indicator and establish rigorous mathematical proofs of their convergence.
Meanwhile, this explicit global time formulation makes RAPID favorable for parallel computation on graphics processing units (GPUs).
RAPID is validated on 75 benchmark systems ranging from 1 to 279 dimensions across chaotic dynamics, chemistry, aerospace, robotics, epidemiology, economics, neuroscience, social science, and complex network systems.
The mean accuracy across all the tested systems is 96.9\%, with speedups of up to 529 times compared with standard off-the-shelf numerical integration solvers.

\section{Results}\label{sec2}
\subsection{Three core techniques in RAPID}\label{subsec:results1}
\begin{figure}[tp]
    \centering
    \includegraphics[width=\linewidth]{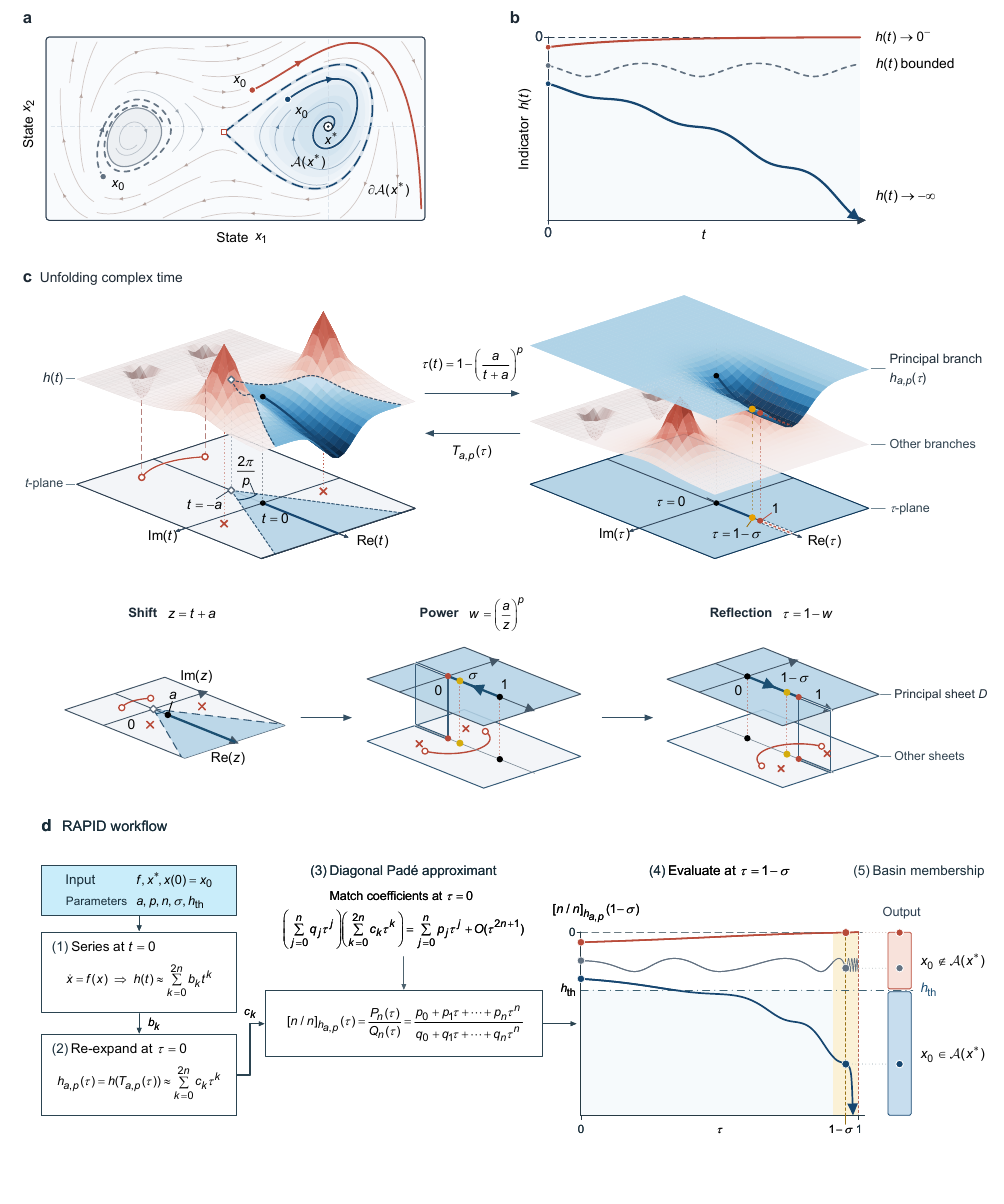}
    \caption{\textbf{Riemann-Analytic Padé Inference of Dynamics (RAPID).}
    \textbf{a,} State space. The shaded region is the basin of attraction $\mathcal{A}(x^\ast)$ of
    the designated equilibrium $x^\ast$, bounded by $\partial\mathcal{A}(x^\ast)$. Blue, grey and red
    curves illustrate trajectories from initial states $x_0$ that converge to $x^\ast$, approach a
    limit cycle, and escape, respectively.
    \textbf{b,} Asymptotic attraction indicator $h(t)$. Along forward trajectories, $h(t)$ diverges
    to $-\infty$ for convergence to $x^\ast$ (blue), oscillates at bounded negative values for the
    limit cycle (grey), and approaches $0^-$ for escape (red).
    \textbf{c,} Unfolding complex time. The shift $z=t+a$, power $w=(a/z)^p$ and reflection
    $\tau=1-w$ ($a>0$, $p>1$) map the sector of vertex $t=-a$ and opening angle $2\pi/p$
    biholomorphically onto the principal sheet $D=\mathbb{C}\setminus[1,\infty)$ (upper blue
    surface), compressing $t\in[0,\infty)$ onto $\tau\in[0,1)$ with inverse $T_{a,p}(\tau)$.
    Singularities (red crosses), branch points (open red circles) and their branch cut (red arc)
    outside the sector are unfolded onto the non-principal sheets (lower surface).
    \textbf{d,} RAPID workflow. Given $f$, $x^\ast$ and $x_0$, RAPID expands $h$ at $t=0$,
    re-expands $h_{a,p}(\tau)=h(T_{a,p}(\tau))$ at $\tau=0$, forms the diagonal Padé approximant
    $[n/n]_{h_{a,p}}(\tau)=P_n(\tau)/Q_n(\tau)$, evaluates it at $\tau=1-\sigma$ (gold band), and
    tests $[n/n]_{h_{a,p}}(1-\sigma)<h_{\mathrm{th}}$ to determine basin membership.}
    \label{fig:methodology}
\end{figure}

Consider a system of $d$-dimensional autonomous ordinary differential equations (ODEs) $\dot{x}=f(x)$ with $f$ analytic in an open domain
$U\subset\mathbb{R}^d$,
and a designated equilibrium $x^\ast\in U$ whose Jacobian $A=\partial f/\partial x|_{x^\ast}$ is Hurwitz.
The basin of attraction $\mathcal{A}(x^\ast)=\{x_0\in U:\lim_{t\to\infty}x(t;x_0)=x^\ast\}$ collects
all initial states whose trajectories remain in $U$ for all $t\ge 0$ and converge to $x^\ast$
(Fig.~\ref{fig:methodology}a).
RAPID determines whether a given $x_0\in U\setminus\{x^\ast\}$ belongs to $\mathcal{A}(x^\ast)$
using only $f$ and its derivatives at $x_0$.

To formulate this decision uniformly across systems, we need a universal, easily constructed scalar observable that sharply distinguishes convergence to $x^\ast$ from all non-convergent fates.
To this end, we construct the asymptotic attraction indicator
\begin{equation}
h(t)=\frac{-1}{\bigl(x(t;x_0)-x^\ast\bigr)^{\mathsf T}M\bigl(x(t;x_0)-x^\ast\bigr)},
\label{eq:indicator}
\end{equation}
where $M$ is a constant symmetric positive-definite matrix, with $M=I$ recovering ref.~\cite{wu2026beyond}.
Since the trajectory cannot reach $x^\ast$ in finite time, $h(t)$ stays finite and exhibits a sharp separation (Fig.~\ref{fig:methodology}b):
\begin{enumerate}
    \item If the trajectory converges to $x^\ast$ as $t\to\infty$, $h(t)$ diverges to $-\infty$.
    \item If the trajectory diverges to infinity as $t\to\infty$, $h(t)$ approaches $0^-$.
    \item If the trajectory is forward-complete and neither converges to $x^\ast$ nor diverges to infinity, $h(t)$ remains bounded and negative.
    \item If the trajectory is forward-incomplete and blows up in finite time, $h(t)$ approaches $0^-$ in finite time.
\end{enumerate}

Because $f$ is analytic, $h(t)$ admits a locally convergent power series at $t=0$.
Yet such a Taylor expansion converges only within the disk bounded by the nearest singularity in the complex-time plane.
To continue beyond this convergence disk, we use rational approximations instead and specifically adopt diagonal Padé approximants.
The convergence of diagonal Padé approximants is guaranteed by Stahl's theorem under certain sufficient conditions on the global complex singularity structure.
These conditions require either that all singularities lie in a compact set of zero logarithmic capacity, or that the function is single-valued and analytic on a domain whose complement contains the singularities and consists of a zero-capacity compact set and analytic arcs.
In practice, such singularities are difficult to enumerate for a general nonlinear dynamical system.
Moreover, different systems and initial states can exhibit markedly different singularity structures, impeding a general convergence guarantee.

To deal with unforeseen singularity structures, we introduce the sectorial time transformation
\begin{equation}
\tau(t)=1-\left(\frac{a}{t+a}\right)^{p},\qquad a>0,\quad p>1,
\label{eq:timemap}
\end{equation}
constructed in three geometric steps (Fig.~\ref{fig:methodology}c).
The shift $z=t+a$ moves the vertex of the open sector
$S_{a,\pi/p}=\{-a+re^{\mathrm{i}\phi}:r>0,\,|\phi|<\pi/p\}$ from $t=-a$ to the origin $z=0$.
The power $w=(a/z)^{p}$ opens $S_{a,\pi/p}$ onto the $w$-plane cut along $(-\infty,0]$ and sends
$t\to\infty$ to $w=0$.
The reflection $\tau=1-w$ then anchors $t=0$ at $\tau=0$ and maps $t\to\infty$ to $\tau=1$.
Globally, $\tau(t)$ unfolds the complex plane onto a multi-sheeted Riemann surface branched at
$\tau=1$ and $\tau=\infty$.
It maps $S_{a,\pi/p}$ biholomorphically onto the principal sheet $D=\mathbb{C}\setminus[1,\infty)$
and sends the rest of the plane, together with any singularities outside $S_{a,\pi/p}$, to the non-principal sheets.
Selecting the principal logarithm $\operatorname{Log}$ singles out the inverse map from $D$ onto $S_{a,\pi/p}$,
\begin{equation}
T_{a,p}(\tau)=a\left[\exp\!\left(\frac{-\operatorname{Log}(1-\tau)}{p}\right)-1\right],
\qquad \tau\in D.
\label{eq:principal-branch}
\end{equation}
Composing the indicator with $T_{a,p}$ defines the transformed asymptotic attraction indicator
\begin{equation}
h_{a,p}(\tau)=h\bigl(T_{a,p}(\tau)\bigr),
\label{eq:transformed}
\end{equation}
which compresses the evolution of $h(t)$ onto $\tau\in[0,1)$ and places its asymptotic dichotomy
at $\tau\to 1^-$.
At $\tau=0$, its first $2n+1$ Taylor coefficients $c_0,\dots,c_{2n}$ follow directly from $x_0$
and derivatives of $f$ at $x_0$ (Methods).
RAPID allocates these $2n+1$ coefficients between a degree-$n$ numerator and
denominator in the diagonal Padé approximant
\begin{equation}
[n/n]_{h_{a,p}}(\tau)=\frac{P_n(\tau)}{Q_n(\tau)}
=\frac{p_0+p_1\tau+\cdots+p_n\tau^{n}}{q_0+q_1\tau+\cdots+q_n\tau^{n}},
\label{eq:pade}
\end{equation}
fixing $p_k$ and $q_k$ so that its expansion at $\tau=0$ matches $c_0,\dots,c_{2n}$ via a linear
system of size $n$ (Fig.~\ref{fig:methodology}d, Methods).
RAPID then evaluates $[n/n]_{h_{a,p}}(\tau)$ at $\tau=1-\sigma$ ($\sigma\in(0,1)$) near $\tau=1$ and compares it with a threshold $h_{\mathrm{th}}$ to determine whether $x_0$ belongs to $\mathcal{A}(x^\ast)$.

Overall, RAPID establishes a universal computational framework that bridges local initial-state information and global asymptotic behavior.
Its mathematical formulation applies universally to any analytic vector field, operating directly on the governing equations without system-specific Lyapunov functions.
Crucially, because all higher-order derivatives are determined solely by the initial state $x_0$ and the governing equations without sequential dependence along the time horizon, they can be computed in parallel on GPUs.
Supported by the convergence theory established below, RAPID opens a new general and parallelizable pathway for inferring nonlinear stability directly from the initial state.

\subsection{Theoretical convergence guarantees for RAPID}\label{subsec:theory}
We now ask whether the Padé reconstruction approaches the exact indicator as more Taylor coefficients are used, that is, as the order $n$ increases.
For Padé approximants this question needs care.
Even where the indicator is analytic, Padé approximants can contain spurious pole--zero pairs, known as Froissart doublets~\cite{stahl1998spurious,gonnet2013robust}.
These pairs are an intrinsic feature of Padé approximation rather than of the function being approximated, and their locations shift unpredictably as the order $n$ changes, which prevents locally uniform convergence.
Convergence is therefore measured in logarithmic capacity ($\operatorname{cap}$), a notion of set size from potential theory~\cite{stahl1997convergence,ransford1995potential}.
On an interval $[0,1-\sigma]$, convergence in capacity means that, for any $\varepsilon>0$, the points where the approximation error exceeds $\varepsilon$ form a set whose capacity, and hence total length, shrinks to zero as $n\to\infty$.
Our first theorem deals with trajectories attracted to the designated equilibrium.

\begin{theorem}\label{thm:main}
Let $\dot{x}=f(x)$ be analytic on an open domain $U\subset\mathbb{R}^d$, and let $x^\ast\in U$
be an equilibrium whose Jacobian $A=\partial f/\partial x|_{x^\ast}$ is Hurwitz. For any
$x_0\in\mathcal{A}(x^\ast)\setminus\{x^\ast\}$, there exist $a_0>0$ and $p_0>1$ such that for any
$a\in(0,a_0]$ and every $p\ge p_0$, the diagonal Padé approximant $[n/n]_{h_{a,p}}$ in
equation~\eqref{eq:pade} of $h_{a,p}$ in equation~\eqref{eq:transformed} converges in capacity to
$h_{a,p}$ on $[0,1)$ as $n\to\infty$, in the sense that for every $\sigma\in(0,1)$ and
$\varepsilon>0$,
\begin{equation}
\lim_{n\to\infty}\operatorname{cap}\left\{\tau\in[0,1-\sigma]:
\bigl|[n/n]_{h_{a,p}}(\tau)-h_{a,p}(\tau)\bigr|>\varepsilon\right\}=0.
\label{eq:thm1-capacity}
\end{equation}
\end{theorem}

Theorem~\ref{thm:main} shows that, for an initial state in the basin of attraction, the local information at $t=0$ suffices to reconstruct the indicator throughout the approach to $x^\ast$.
As $n$ increases, the approximant matches $h_{a,p}$ on any interval $[0,1-\sigma]$, and because $\tau\to 1$ corresponds to $t\to\infty$, a small $\sigma$ extends this agreement to arbitrarily late times.
A single choice of $a$ and $p$ serves every such interval, so the time transformation brings the entire infinite horizon within reach of an approximant constructed at $\tau=0$.

To obtain a convergence guarantee without assuming attraction to $x^\ast$, we consider an arbitrary initial state over a prescribed finite horizon $L\in(0,T_{\max}(x_0))$, where $T_{\max}(x_0)$ is the maximal forward existence time.
Composing $T_{a,p}$ with a Möbius transformation generalizes it to the finite-horizon time transformation
\begin{equation}
T_{a,p}^{(L)}(\tau)=\frac{L\,T_{a,p}(\tau)}{L+a+T_{a,p}(\tau)},\qquad \tau\in D,
\label{eq:finite-timemap}
\end{equation}
which maps $\tau\in[0,1)$ onto $t\in[0,L)$ and reduces to $T_{a,p}$ as $L\to\infty$.
The corresponding indicator is $h_{a,p}^{(L)}(\tau)=h\bigl(T_{a,p}^{(L)}(\tau)\bigr)$.

\begin{theorem}\label{thm:finite-time}
Under the same assumptions on $f$, $U$ and $x^\ast$ in Theorem~\ref{thm:main}, for any $x_0\in U\setminus\{x^\ast\}$ and any
$L\in(0,T_{\max}(x_0))$, there exist $a_0>0$ and $p_0>1$ such that for any $a\in(0,a_0]$ and every
$p\ge p_0$, the diagonal Padé approximant $[n/n]_{h_{a,p}^{(L)}}$ of $h_{a,p}^{(L)}$ converges in
capacity to $h_{a,p}^{(L)}$ on $[0,1)$ as $n\to\infty$, in the sense that for every
$\sigma\in(0,1)$ and $\varepsilon>0$,
\begin{equation}
\lim_{n\to\infty}\operatorname{cap}\left\{\tau\in[0,1-\sigma]:
\bigl|[n/n]_{h_{a,p}^{(L)}}(\tau)-h_{a,p}^{(L)}(\tau)\bigr|>\varepsilon\right\}=0.
\label{eq:thm2-capacity}
\end{equation}
\end{theorem}

Theorem~\ref{thm:finite-time} applies to any trajectory over a prescribed finite horizon within its existence interval, regardless of whether it eventually converges, oscillates or escapes.
The admissible mapping parameters may depend on both the initial state and the selected horizon.
Together, the two theorems establish convergence guarantees for the same scalar reconstruction principle across attracting and non-attracting trajectories.
The proofs are provided in Supplementary Note~\ref{S-note:proof}.

Both theorems establish the existence of parameter bounds $a_0$ and $p_0$ ensuring that the complexified trajectory extends holomorphically across the entire preimage of $D$ under the time transformation.
This condition is only sufficient, since both theorems remain valid even when the preimage contains non-branching singularities, provided that they lie in a set of zero capacity, such as isolated poles or isolated essential singularities.
Accordingly, the numerical evaluations that follow do not restrict $a$ and $p$ to enforce a strictly holomorphic sector, and they adopt $T_{a,p}$ throughout because $T_{a,p}^{(L)}$ yields comparable results while requiring an additional horizon parameter $L$.
How branch-point singularities and time-transformation design govern the convergence rate is
examined in the Discussion.

\subsection{Distinguishing designated attraction from alternative fates}\label{subsec:fates}
\begin{figure}[tp]
    \centering
    \includegraphics[width=\linewidth]{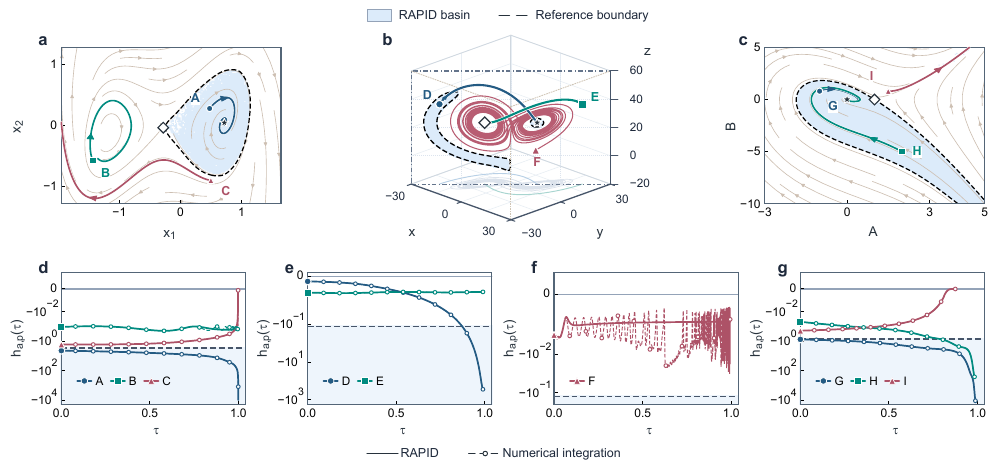}
    \caption{%
        \textbf{RAPID separates convergence to the designated equilibrium
        from alternative trajectory fates.}
        \textbf{a}--\textbf{c}, Basins of attraction and representative
        trajectories for the nonlinear oscillator
        (\textbf{a}, trajectories A--C), the Lorenz system
        (\textbf{b}, planar basin slice and three-dimensional trajectories
        D--F) and the magnetohydrodynamic amplitude equations
        (\textbf{c}, trajectories G--I).
        Trajectories A, D, G and H converge to $x^\ast$, whereas B
        approaches a limit cycle, C diverges, E settles at an
        alternative equilibrium, F evolves chaotically and I blows up in
        finite time.
        In \textbf{a}--\textbf{c}, light blue shading denotes the RAPID basin, black dashed curves
        mark the reference boundary, filled symbols indicate initial
        states, stars mark designated equilibria $x^\ast$ and open diamonds
        mark other equilibria.
        \textbf{d}--\textbf{g}, Transformed indicator $h_{a,p}(\tau)$
        from RAPID (solid curves) and numerical integration (thin dashed curves
        with open circles)
        for trajectories A--C (\textbf{d}), D and E (\textbf{e}),
        F (\textbf{f}) and G--I (\textbf{g}).
        Horizontal dashed lines mark the classification threshold
        $h_{\mathrm{th}}$, with light blue shading below indicating the
        acceptance region for $\mathcal{A}(x^\ast)$.
    }
    \label{fig:typical}
\end{figure}

With these convergence guarantees established, we first illustrate how RAPID separates convergence to the designated equilibrium from alternative fates.
The three representative models in Fig.~\ref{fig:typical} together display six asymptotic behaviors commonly encountered in nonlinear dynamical systems.
Besides trajectories converging to the designated equilibrium, the planar nonlinear oscillator exhibits limit-cycle oscillation and infinite-time divergence, the multistable Lorenz system exhibits convergence to an alternative equilibrium and chaos, and the magnetohydrodynamic amplitude equations exhibit finite-time blow-up.
For the initial states inside $\mathcal{A}(x^\ast)$, namely A, D, G and H in Fig.~\ref{fig:typical}a--c, RAPID reconstructs the transformed indicator $h_{a,p}(\tau)$ from derivatives at the initial state alone (Methods and Supplementary Note~\ref{S-note:algorithm}).
Its diagonal Padé approximant closely tracks the numerical reference and drops steeply toward $-\infty$ as $\tau$ approaches 1, as expected for trajectories converging to $x^\ast$ (Fig.~\ref{fig:typical}d,e,g).

By contrast, for every non-converging trajectory in Fig.~\ref{fig:typical}, $[n/n]_{h_{a,p}}(\tau)$ reproduces the bounded or vanishing asymptotic behavior expected outside $\mathcal{A}(x^\ast)$ near $\tau=1$.
Settling at an alternative equilibrium along E in Fig.~\ref{fig:typical}b,e keeps $[n/n]_{h_{a,p}}(\tau)$ at a constant negative level.
For sustained oscillations along the limit-cycle trajectory B in Fig.~\ref{fig:typical}a,d and the chaotic trajectory F in Fig.~\ref{fig:typical}b,f, infinitely many cycles accumulate toward $\tau=1$, so finite-order rational approximants smooth the compressed late-stage fluctuations rather than resolving every cycle.
Even without tracking every oscillation, $[n/n]_{h_{a,p}}(\tau)$ still captures the bounded negative asymptotic behavior rather than diverging toward $-\infty$.
For escaping trajectories C and I, $[n/n]_{h_{a,p}}(\tau)$ closely tracks the numerical reference as it rises toward $0^-$, capturing both infinite-time divergence and finite-time blow-up (Fig.~\ref{fig:typical}d,g).
Thus, even where $[n/n]_{h_{a,p}}(\tau)$ departs from transient details of non-converging trajectories, it preserves the sharp asymptotic separation predicted by equation~\eqref{eq:indicator}, so that the RAPID-inferred basins (light blue shading) closely match the numerical integration boundaries (black dashed curves) in Fig.~\ref{fig:typical}a--c (Supplementary Note~\ref{S-note:benchmarks} and Supplementary Table~\ref{S-tab:typical-results}, with model equations in Supplementary Note~\ref{S-note:models}).

\subsection{Broad applicability across different fields of studies}\label{subsec:generality}
We next evaluate RAPID across diverse nonlinearities, timescales and dimensions, progressing from chaotic systems to cross-domain models and complex network systems.

\begin{figure}[tp]
    \centering
    \includegraphics[width=\linewidth]{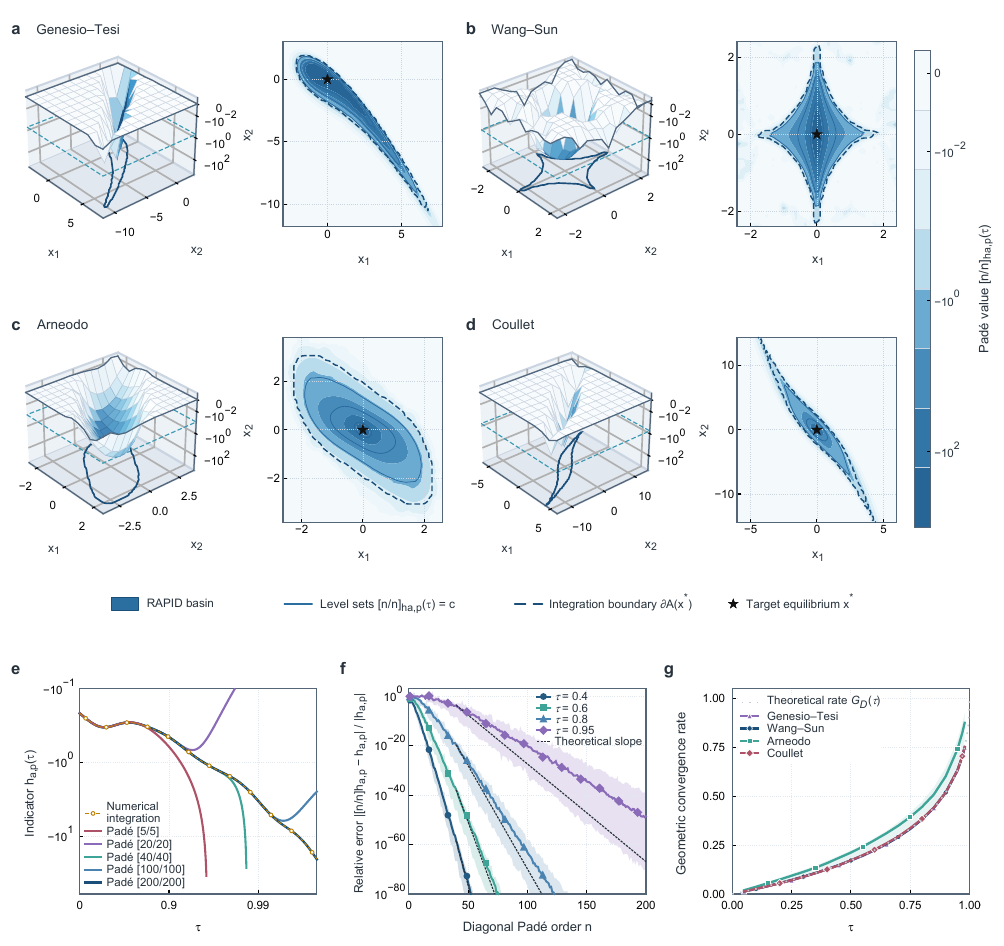}
    \caption{%
        \textbf{Padé approximant landscapes and geometric convergence at the theoretical rate.}
        \textbf{a}--\textbf{d}, Diagonal Padé approximant surfaces on the left and planar basin cross-sections on the right at $\tau=1-\sigma$ for the Genesio--Tesi (\textbf{a}), Wang--Sun (\textbf{b}), Arneodo (\textbf{c}) and Coullet (\textbf{d}) systems.
        Blue shading, solid contours, dashed curves and black stars denote RAPID basins, approximant level sets, integration boundaries $\partial\mathcal{A}(x^\ast)$ and designated equilibria $x^\ast$, respectively.
        \textbf{e}, Diagonal Padé approximants from $[5/5]$ to $[200/200]$ (solid curves) compared with numerical integration (golden-brown dashed curve with open circles) along an attracting trajectory of the Arneodo system.
        \textbf{f}, Relative approximation error versus diagonal Padé order $n$ at $\tau=0.4$, $0.6$, $0.8$ and $0.95$ for the Arneodo system. Dotted lines show the theoretical scaling $G_D(\tau)^{2n}$ from equation~(\ref{eq:stahl-rate}).
        \textbf{g}, Empirical geometric convergence rates across $\tau$ for the four systems in \textbf{a}--\textbf{d}. The dotted curve shows the theoretical rate $G_D(\tau)$.
        In \textbf{f} and \textbf{g}, solid curves with markers and shaded bands indicate medians and minimum-to-maximum ranges across six attracting trajectories per system.
    }
    \label{fig:chaotic_systems}
\end{figure}

\noindent\textbf{Chaotic systems.}
The first benchmark comprises 33 systems from the chaotic-dynamics literature spanning three to six dimensions, under parameter regimes where a stable designated equilibrium $x^\ast$ coexists with alternative fates such as other attractors or unbounded escape.
Across these systems, RAPID attains a mean classification accuracy of 97.4\%, with individual accuracies compiled in Supplementary Table~\ref{S-tab:chaotic-results} alongside the system equations and parameters in Supplementary Note~\ref{S-note:models}.
Representative results for the Genesio--Tesi, Wang--Sun, Arneodo and Coullet systems in Fig.~\ref{fig:chaotic_systems}a--d show that the RAPID estimate at $\tau=1-\sigma$ forms a steep negative trough inside $\mathcal{A}(x^\ast)$ while remaining near zero outside, so its level sets and threshold contours recover diverse basin geometries matching the numerical integration boundary.
Along an attracting trajectory of the Arneodo system in Fig.~\ref{fig:chaotic_systems}e, increasing the Padé order progressively extends accurate tracking of $h_{a,p}(\tau)$ closer to $\tau=1$ relative to numerical integration.
To numerically support our convergence theorem on the same system, we evaluate sampled attracting trajectories in Fig.~\ref{fig:chaotic_systems}f, where the relative error at $\tau=0.4$, $0.6$, $0.8$ and $0.95$ decays exponentially with order $n$ along the theoretical scaling $G_D(\tau)^{2n}$ set by the convergence rate
\begin{equation}\label{eq:stahl-rate}
G_D(\tau) = \exp\bigl(-g_D(\tau,0)\bigr) = \frac{1-\sqrt{1-\tau}}{1+\sqrt{1-\tau}}, \qquad \tau \in [0,1),
\end{equation}
where $g_D(\tau,0)$ denotes the Green function of the principal sheet $D=\mathbb{C}\setminus[1,\infty)$ with logarithmic pole at the expansion origin $\tau=0$ (Supplementary equation~(\ref{S-eq:green-explicit})).
Across all four systems from Fig.~\ref{fig:chaotic_systems}a--d, the empirical geometric convergence rates in Fig.~\ref{fig:chaotic_systems}g closely follow $G_D(\tau)$ over $\tau\in(0,1)$, confirming that diagonal Padé approximation of the time-transformed indicator $h_{a,p}(\tau)$ in RAPID matches our theoretical prediction across distinct nonlinear vector fields.

\begin{figure}[tp]
    \centering
    \includegraphics[width=\linewidth]{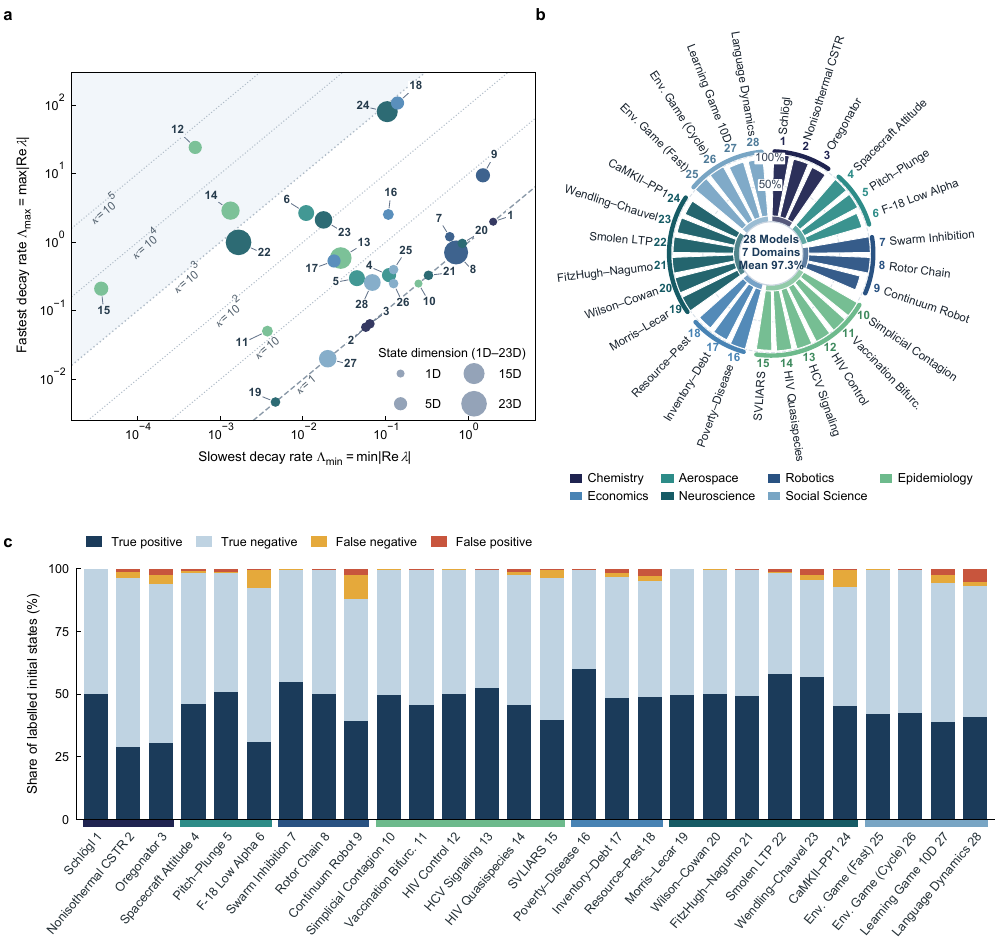}
    \caption{%
        \textbf{Classification accuracy across application domains and multiscale modal decay rates.}
        \textbf{a}, Fastest decay rate $\Lambda_{\max}=\max|\operatorname{Re}\lambda|$ versus
        slowest decay rate $\Lambda_{\min}=\min|\operatorname{Re}\lambda|$ of $\partial f/\partial x|_{x^\ast}$ at the
        designated equilibrium $x^\ast$, with dashed and dotted lines marking constant decay-rate
        ratios $\kappa=\Lambda_{\max}/\Lambda_{\min}$. Both rates are expressed in the reciprocal
        time unit of the corresponding model. Marker size encodes state dimension (1--23),
        colors indicate application domains and numbers index the models in \textbf{b} and
        \textbf{c}.
        \textbf{b}, Classification accuracy for each of the 28 models across seven application
        domains, with mean accuracy across models reported at the center.
        \textbf{c}, Shares of true-positive, true-negative, false-negative and false-positive
        classifications among labeled initial states relative to numerical integration.
    }
    \label{fig:interdisciplinary_systems}
\end{figure}

\noindent\textbf{Cross-domain models.} A second suite of 28 dynamical models spans chemistry, aerospace, robotics, epidemiology, economics, neuroscience, and social science across 1 to 23 dimensions, combining polynomial, rational, exponential, trigonometric, and fractional-power nonlinearities.
In the decay-rate plane of Fig.~\ref{fig:interdisciplinary_systems}a, the fastest and slowest modal decay rates $\Lambda_{\max}$ and $\Lambda_{\min}$ at $x^\ast$ each vary over more than four orders of magnitude, with the stiffness ratio $\kappa=\Lambda_{\max}/\Lambda_{\min}$ ranging from $1$ to nearly $10^5$ and placing several models in strongly stiff regimes separating rapid initial relaxation from slow asymptotic settling.
Across this entire stiffness range, RAPID achieves classification accuracies from 87.8\% to 100\% with a mean of 97.3\% under full-dimensional Monte Carlo sampling centered at $x^\ast$ in Fig.~\ref{fig:interdisciplinary_systems}b, with detailed results in Supplementary Table~\ref{S-tab:domain-results} and model equations in Supplementary Note~\ref{S-note:models}.
Furthermore, the classification breakdown in Fig.~\ref{fig:interdisciplinary_systems}c shows substantial shares of both true positives and true negatives on every model while false-negative and false-positive proportions remain consistently small, confirming balanced discrimination of attracting and non-attracting states without systematic basin underestimation or boundary inflation.

\begin{figure}[tp]
    \centering
    \includegraphics[width=\linewidth,height=0.83\textheight,keepaspectratio]{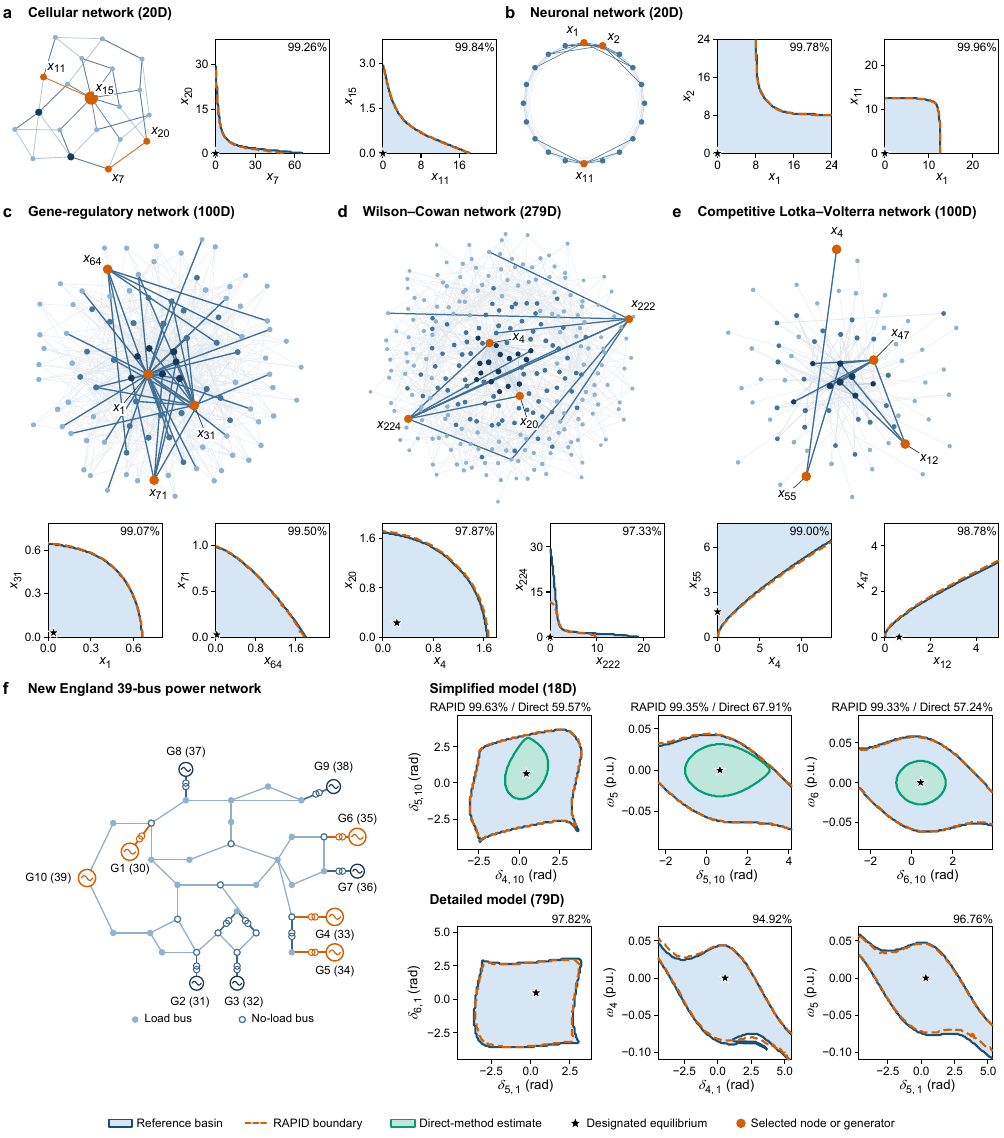}
    \caption{%
      \textbf{Scaling to high-dimensional complex networks.}
      \textbf{a}--\textbf{f}, Network topologies and basin-of-attraction slices on selected nodes for six complex networks: cellular (20D, \textbf{a}), neuronal (20D, \textbf{b}), gene-regulatory (100D, \textbf{c}), Wilson--Cowan (279D, \textbf{d}), competitive Lotka--Volterra (100D, \textbf{e}) and New England 39-bus power networks (\textbf{f}).
      In \textbf{a}--\textbf{e}, each network topology is shown alongside two basin slices on selected node pairs.
      In \textbf{f}, the power-grid topology is shown alongside three generator basin slices each for the simplified model (18D, upper row) and the detailed model (79D, lower row).
      Filled and open symbols in the topology indicate load and no-load buses, with bus numbers in parentheses.
      The angle $\delta_{i,j}$ of generator G$i$ is measured relative to G$j$, and speed deviations $\omega_i$ are given in per unit (p.u.).
      Blue shading denotes the reference basin, orange dashed curves mark RAPID boundaries, and black stars mark designated equilibria $x^\ast$ projected onto the slices.
        Orange symbols mark the selected nodes in \textbf{a}--\textbf{e} and the generators defining the slices in \textbf{f}, including the angle references G10 and G1.
      In the simplified-model slices of \textbf{f}, green regions show Lyapunov direct-method basin estimates with the critical energy level determined by the closest unstable equilibrium point.
      Percentages report agreement with numerical integration over each $101\times101$ grid. In the simplified-model slices, paired values give RAPID and direct-method agreement, respectively.
}
    \label{fig:complex_network_systems}
\end{figure}

\noindent\textbf{Complex network systems.} RAPID scales directly to complex dynamical networks ranging from 18 to 279 dimensions, where basin-of-attraction slices on selected nodes are shown in Fig.~\ref{fig:complex_network_systems}.
Across two such slices per network for the 20-dimensional cellular and neuronal networks, the 100-dimensional gene-regulatory network, the 279-dimensional Wilson--Cowan network and the 100-dimensional competitive Lotka--Volterra network in Fig.~\ref{fig:complex_network_systems}a--e, RAPID captures sharp and curved slice boundaries with classification accuracies from 97.33\% to 99.96\%.
The New England 39-bus power network in Fig.~\ref{fig:complex_network_systems}f can be modeled at two levels of detail: a simplified model of generator swing dynamics (18D) and a detailed model that additionally includes internal electromagnetic dynamics and active controllers (79D).
The simplified model admits an analytical energy function, and taking its value at the closest unstable equilibrium point as the critical energy level yields a basin estimate, a well-known application of Lyapunov's direct method to power grids.
Even in this idealized setting, the direct-method estimates remain conservative at 57.24\% to 67.91\% accuracy, whereas RAPID reaches 99.33\% to 99.63\% across the same slices.
Once internal electromagnetic dynamics and active controllers are included in the detailed model, an analytical energy function can no longer be constructed, yet RAPID still maintains 94.92\% to 97.82\% accuracy.
Full-space classification results for all networks are listed in Supplementary Table~\ref{S-tab:network-results}, and the network models and parameters in Supplementary Note~\ref{S-note:models}.

\subsection{Computational advantage}\label{subsec:efficiency}
\begin{figure}[tp]
    \centering
    \includegraphics[width=\linewidth]{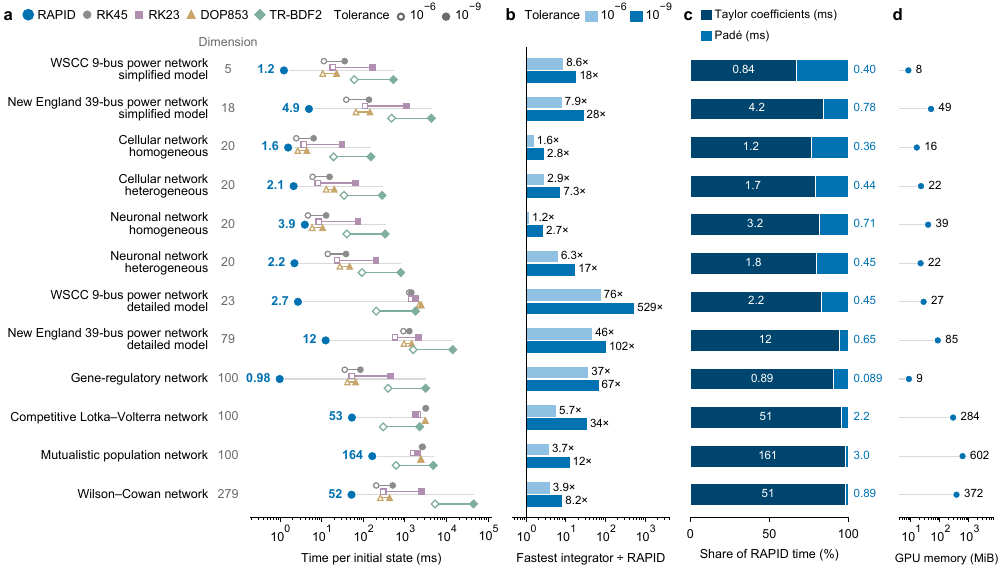}
    \caption{%
    \textbf{Speedup over GPU integrators and memory footprint per initial state across complex networks.}
    \textbf{a}, GPU computation time per initial state for RAPID and four GPU integrators: the explicit
    Dormand--Prince (RK45) and Bogacki--Shampine (RK23) Runge--Kutta pairs, the eighth-order
    Dormand--Prince method (DOP853) and the trapezoidal rule combined with the second-order
    backward differentiation formula (TR-BDF2).
    Open and filled markers indicate integrator runs with error tolerances of $10^{-6}$ and $10^{-9}$, respectively.
    Dimension gives the number of dynamical state variables in each model.
    Blue labels give mean RAPID computation times per initial state in milliseconds.
    \textbf{b}, Mean computation time per initial state of the fastest integrator divided by that of RAPID, for each integrator tolerance.
    \textbf{c}, Shares of RAPID computation time spent on Taylor-coefficient computation and Padé evaluation. White labels within the dark segments give mean coefficient times and blue labels to the right give mean Padé times, both in milliseconds.
    \textbf{d}, Peak RAPID GPU memory usage (MiB).
}
    \label{fig:method_comparison}
\end{figure}

Many applications, including real-time control and rapid screening of perturbations, require the fate of individual initial states.
We therefore time classification at batch size one on an NVIDIA GeForce RTX 4090 D GPU across the 12 complex network system configurations in Fig.~\ref{fig:method_comparison}a, comparing RAPID under the parameter settings of the preceding section with four adaptive GPU integrators at tolerances of $10^{-6}$ and $10^{-9}$ (Supplementary Note~\ref{S-note:benchmarks}): the explicit Runge--Kutta pairs of Dormand and Prince of orders 5 and 4 (RK45)~\cite{dormand1980family} and of Bogacki and Shampine of orders 3 and 2 (RK23)~\cite{bogacki1989pair}, the eighth-order Dormand--Prince method (DOP853)~\cite{prince1981high,hairer1993solving} and the implicit method combining the trapezoidal rule with the second-order backward differentiation formula (TR-BDF2)~\cite{bank1985transient,hosea1996analysis}.
Across all 12 configurations, RAPID is faster than every integrator at both tolerances, requiring 0.98 to 164~ms of computation time per initial state (Supplementary Table~\ref{S-tab:runtime}).

Numerical integrators must march along the entire trajectory toward $x^\ast$, and tighter tolerances demand more steps.
The speedup over the fastest integrator therefore widens on every configuration from $10^{-6}$ to $10^{-9}$, spanning 1.2$\times$--76$\times$ and 2.7$\times$--529$\times$, respectively (Fig.~\ref{fig:method_comparison}b).
The largest speedups arise on models with widely separated time scales, reaching 76$\times$ and 529$\times$ on the 23-dimensional detailed model of the Western Systems Coordinating Council (WSCC) 9-bus system, 46$\times$ and 102$\times$ on the 79-dimensional New England 39-bus detailed model and 37$\times$ and 67$\times$ on the 100-dimensional gene-regulatory network.

Taylor-coefficient computation at $x_0$ accounts for most of the RAPID time (Fig.~\ref{fig:method_comparison}c), taking 0.84 to 161~ms.
Once these coefficients are available, a single evaluation of the Padé approximant at $\tau=1-\sigma$ takes only 0.089 to 3.0~ms, so inferring the asymptotic fate from local derivatives adds little cost, and the runtime concentrates in a derivative computation that is amenable to parallelization, with peak GPU memory usage shown in Fig.~\ref{fig:method_comparison}d.

\section{Discussion}\label{sec:discussion}
RAPID offers a distinct perspective on nonlinear stability assessment.
Rather than marching trajectories forward in real time or constructing system-specific Lyapunov functions in state space, our results show that asymptotic fate can be inferred by reshaping the complex-time geometry around the initial state.
Across diverse scientific domains and high-dimensional complex networks, this approach achieves accurate basin classification with fast single-state GPU execution, showing promise for time-critical stability assessment.

Across these benchmarks, RAPID operates without enforcing the strictly singularity-free complex-time sector used to prove Theorems~\ref{thm:main} and~\ref{thm:finite-time}, because the resulting bounds on $a$ and $p$ are only sufficient.
Indeed, the sector $S_{a,\pi/p}$ may contain off-axis singularities of the trajectory without affecting either convergence or its rate, provided that they are non-branching and lie in a compact subset of $S_{a,\pi/p}$ of zero logarithmic capacity, such as finitely many poles or isolated essential singularities.
Branch points inside the sector act differently.
The Padé poles then condense along the minimal-capacity cut set that renders $h_{a,p}$ single-valued on $D$, strengthening the obstruction to analytic continuation and generally lowering the convergence rate.
Moreover, if this cut set crosses the interval $[0,1-\sigma]$, the approximants converge to a different branch beyond the crossing, rendering classification at $\tau=1-\sigma$ unreliable.
Balancing a wider sector, which makes asymptotic behavior accessible at lower Padé orders, against the risk of admitting branch points that slow or prevent convergence to $h_{a,p}$ on $[0,1-\sigma]$ therefore makes the choice of $a$ and $p$ an important direction for future work.

The computational structure of RAPID also offers substantial room for further acceleration.
Execution time is governed primarily by how fast high-order Taylor coefficients can be computed at $x_0$.
In our current implementation, these coefficients are generated recursively order by order, exploiting parallelism across state components only within each order.
Where coupling sparsity and expansion order keep symbolic growth tractable, precomputing explicit expressions for the coefficients as functions of $x_0$ would allow all orders to be evaluated concurrently once an initial state is specified, a workload well suited to GPUs and tensor accelerators.
Because the inference itself reduces to evaluating a rational approximant, every advance in computing high-order derivatives translates directly into faster inference of asymptotic fate.

\section{Methods}\label{methods}
\subsection{Computational procedure}\label{sec:methods-formulation}
RAPID starts from the initial-value problem of the Results in physical time,
\begin{equation}
\frac{\mathrm{d}x}{\mathrm{d}t}=f(x),\qquad x(0)=x_0.
\label{eq:ode-time}
\end{equation}
Along this trajectory, the indicator of equation~\eqref{eq:indicator} is $h(t)=-1/\Phi(t)$, with the squared distance
\begin{equation}
\Phi(t)=\bigl(x(t;x_0)-x^\ast\bigr)^{\mathsf T}M\bigl(x(t;x_0)-x^\ast\bigr),
\label{eq:squared-distance}
\end{equation}
and the transformed indicator of equation~\eqref{eq:transformed} is $h_{a,p}(\tau)=-1/\Phi_{a,p}(\tau)$ with $\Phi_{a,p}(\tau)=\Phi\bigl(T_{a,p}(\tau)\bigr)$.
Diagonal Padé approximants obey the reciprocity $[n/n]_{1/g}=1/[n/n]_g$ whenever $g(0)\neq0$~\cite{baker1996pade}.
Because $\Phi_{a,p}(0)>0$, this gives
\begin{equation}
[n/n]_{h_{a,p}}(\tau)=\frac{-1}{[n/n]_{\Phi_{a,p}}(\tau)}.
\label{eq:pade-reciprocity}
\end{equation}
RAPID therefore approximates $\Phi_{a,p}$ instead of $h_{a,p}$.
As a quadratic form in the trajectory, $\Phi_{a,p}$ has Taylor coefficients that follow from those of the trajectory by products alone, whereas those of $h_{a,p}$ would also require a series division.
RAPID constructs $[n/n]_{\Phi_{a,p}}$ from the truncated Taylor series
\begin{equation}
\Phi_{a,p}(\tau)=\sum_{k=0}^{2n}\varphi_k\tau^{k}+O(\tau^{2n+1})
\label{eq:rapid-procedure}
\end{equation}
and obtains $[n/n]_{h_{a,p}}$ from equation~\eqref{eq:pade-reciprocity}.
This takes two steps.
First, RAPID computes the Taylor coefficients $\varphi_0,\dots,\varphi_{2n}$ of $\Phi_{a,p}$ at $\tau=0$ from $f$ and its derivatives at $x_0$ (Computation of Taylor coefficients).
Second, it computes from these coefficients the value of $[n/n]_{\Phi_{a,p}}$ at $\tau=1-\sigma$, which equation~\eqref{eq:pade-reciprocity} turns into that of $[n/n]_{h_{a,p}}$ (Padé approximants and Quotient--difference algorithm).

\subsection{Computation of Taylor coefficients}\label{sec:methods-coefficients}
Because $f$ is analytic, the trajectory is analytic near the initial time, and the Taylor coefficients $\varphi_k$ follow directly from the differential equation.
Differentiating the right-hand side of equation~\eqref{eq:ode-time} repeatedly yields the derivatives of $x$ of any order at $t=0$, and the derivatives of $\Phi$ then follow by the product rule.
The resulting expressions, however, grow rapidly in size with the order.

To reach high orders, RAPID instead uses the Taylor series method for differential equations~\cite{corliss1982solving,barrio2011breaking}, which generates the coefficients recursively.
Its principle is to write each state variable as a power series in time, to substitute these series into the differential equation, and to compare the coefficients of the same order on both sides.
The nonlinear terms are decomposed into elementary operations, whose Taylor coefficients follow from those of their operands by standard recurrences (Supplementary Note~\ref{S-note:algorithm}), for example the Cauchy product $z_k=\sum_{l=0}^{k}u_l\,v_{k-l}$ for $z=uv$.
Only the zeroth-order terms require evaluating elementary functions, and all higher coefficients follow by arithmetic.

RAPID applies the method in physical time and transfers the result to $\tau$ afterwards.
Expanding $x(t;x_0)=\sum_{k\ge0}x_kt^k$ in equation~\eqref{eq:ode-time} and comparing the coefficients of $t^k$ on both sides gives
\begin{equation}
x_{k+1}=\frac{[f(x)]_k}{k+1},\qquad k=0,1,2,\dots,
\label{eq:taylor-recursion}
\end{equation}
where $[\,\cdot\,]_k$ denotes the coefficient of the $k$th power of the expansion variable.
The recursion is explicit, because $[f(x)]_k$ depends only on $x_0,\dots,x_k$, so the entire sequence is determined by $x_0$ and the derivatives of $f$ at $x_0$.
The coefficients $\Phi_k$ of $\Phi(t)$ in equation~\eqref{eq:squared-distance} then follow from one further Cauchy product,
\begin{equation}
\begin{aligned}
\Phi_0&=\bigl(x_0-x^\ast\bigr)^{\mathsf T}M\bigl(x_0-x^\ast\bigr),\\
\Phi_{k+1}&=2\bigl(x_0-x^\ast\bigr)^{\mathsf T}M\,x_{k+1}+\sum_{j=1}^{k}x_j^{\mathsf T}M\,x_{k+1-j}.
\end{aligned}
\label{eq:phi-coefficients}
\end{equation}

To transfer these coefficients to $\tau$, we expand the time transformation of equation~\eqref{eq:principal-branch} at $\tau=0$,
\begin{equation}
t=T_{a,p}(\tau)=\sum_{k\ge1}\theta_k\tau^{k}.
\label{eq:T-series}
\end{equation}
Substituting this series into $\Phi(t)=\sum_{j\ge0}\Phi_jt^{j}$ and collecting the powers of $\tau$ gives
\begin{equation}
\varphi_0=\Phi_0,\qquad
\varphi_k=\sum_{j=1}^{k}\Phi_j\,C_{kj},\qquad
C_{kj}=\bigl[T_{a,p}(\tau)^{j}\bigr]_k.
\label{eq:composition}
\end{equation}
Because the series in equation~\eqref{eq:T-series} has no constant term, each $\varphi_k$ involves only $\Phi_0,\dots,\Phi_k$, so the $2n+1$ coefficients needed for $[n/n]_{\Phi_{a,p}}$ require only as many coefficients of $\Phi$.
The coefficients $C_{kj}$ follow from the identity $(1-\tau)T_{a,p}'=(a+T_{a,p})/p$ as $C_{00}=1$ and
\begin{equation}
C_{kj}=\frac{a\,j\,C_{k-1,j-1}+\bigl((k-1)p+j\bigr)C_{k-1,j}}{kp},\qquad 1\le j\le k,
\label{eq:transform-table}
\end{equation}
with $C_{k0}=0$ for $k\ge1$ and $C_{k-1,k}=0$.

\subsection{Padé approximants}\label{sec:methods-pade}
The Taylor series of $\Phi_{a,p}$ at $\tau=0$ converges only in the largest disk free of singularities, which in general does not reach $\tau=1-\sigma$.
Padé approximants extend the series beyond this disk~\cite{baker1996pade}.
They replace the truncated series by a rational function, whose poles can represent the singularities that limit the series, and thereby continue the function analytically over a much larger region.

For a function with Taylor series $g(\tau)=\sum_{k\ge0}g_k\tau^k$, the diagonal Padé approximant $[n/n]_g=P_n/Q_n$ is the ratio of two polynomials of degree at most $n$, of the form of equation~\eqref{eq:pade} with $q_0=1$, whose expansion agrees with $g$ up to order $\tau^{2n}$, that is,
\begin{equation}
Q_n(\tau)\,g(\tau)-P_n(\tau)=O(\tau^{2n+1}).
\label{eq:pade-condition}
\end{equation}
Because $P_n$ has degree at most $n$, the coefficients of $\tau^{n+1},\dots,\tau^{2n}$ in equation~\eqref{eq:pade-condition} involve only $q_1,\dots,q_n$, and those of $\tau^{0},\dots,\tau^{n}$ then give $p_0,\dots,p_n$:
\begin{equation}
\begin{pmatrix}
g_n & g_{n-1} & \cdots & g_1\\
g_{n+1} & g_n & \cdots & g_2\\
\vdots & \vdots & \ddots & \vdots\\
g_{2n-1} & g_{2n-2} & \cdots & g_n
\end{pmatrix}
\begin{pmatrix} q_1\\ q_2\\ \vdots\\ q_n \end{pmatrix}
=-\begin{pmatrix} g_{n+1}\\ g_{n+2}\\ \vdots\\ g_{2n} \end{pmatrix},
\qquad
p_k=\sum_{j=0}^{k}q_j\,g_{k-j},\quad k=0,\dots,n.
\label{eq:pade-system}
\end{equation}
When the matrix in equation~\eqref{eq:pade-system} is nonsingular, $Q_n$, and hence $[n/n]_g$, is unique.

\subsection{Quotient--difference algorithm}\label{sec:methods-qd}
RAPID needs only the values of the approximants at $\tau=1-\sigma$, not the coefficients of $P_n$ and $Q_n$, so it does not solve equation~\eqref{eq:pade-system}.
It uses instead the classical correspondence between Padé approximants and continued fractions, which links the approximants of successive orders and yields their values directly~\cite{baker1996pade}.
The series of $\Phi_{a,p}$ can be written as the continued fraction
\begin{equation}
\Phi_{a,p}(\tau)=\cfrac{\varphi_0}{1-\cfrac{\alpha_1\tau}{1-\cfrac{\alpha_2\tau}{1-\cfrac{\alpha_3\tau}{1-\cdots}}}}.
\label{eq:c-fraction}
\end{equation}
Each level of the fraction fixes one further Taylor coefficient: truncated after $\alpha_k$, it is a rational function whose expansion agrees with $\Phi_{a,p}$ up to order $\tau^{k}$.
The truncation after $\alpha_{2n}$ has numerator and denominator of degree $n$ and agrees up to order $\tau^{2n}$, so by uniqueness it is $[n/n]_{\Phi_{a,p}}$.

The coefficients $\alpha_1,\dots,\alpha_{2n}$ follow from $\varphi_0,\dots,\varphi_{2n}$ by Rutishauser's quotient--difference (qd) algorithm~\cite{rutishauser1954quotienten}.
It requires that the matrix in equation~\eqref{eq:pade-system} with $g=\Phi_{a,p}$, and the matrix obtained from it by lowering every index by one, be nonsingular for every order up to $n$.
The algorithm fills a table of quotients $q_k^{(j)}$ and differences $e_k^{(j)}$, starting from the ratios of consecutive Taylor coefficients,
\begin{equation}
\begin{aligned}
&e_0^{(j)}=0,\qquad q_1^{(j)}=\frac{\varphi_{j+1}}{\varphi_j},\\
&e_k^{(j)}=q_k^{(j+1)}-q_k^{(j)}+e_{k-1}^{(j+1)},\qquad q_{k+1}^{(j)}=\frac{e_k^{(j+1)}}{e_k^{(j)}}\,q_k^{(j+1)},\\
&\alpha_{2k-1}=q_k^{(0)},\qquad \alpha_{2k}=e_k^{(0)},
\end{aligned}
\label{eq:qd}
\end{equation}
for $k\ge1$ and $j\ge0$.

To evaluate the approximants, RAPID writes the truncation after $\alpha_k$ as a single fraction $\mathcal A_k(\tau)/\mathcal B_k(\tau)$.
After $\alpha_1$ the truncation is $\varphi_0/(1-\alpha_1\tau)$, and after $\alpha_2$ it is $\varphi_0(1-\alpha_2\tau)/(1-\alpha_1\tau-\alpha_2\tau)$.
In general, appending the level $\alpha_k\tau$ updates the numerator and the denominator by the fundamental recurrence formulas of continued fractions~\cite{baker1996pade},
\begin{equation}
\mathcal A_k=\mathcal A_{k-1}-\alpha_k\tau\,\mathcal A_{k-2},\qquad
\mathcal B_k=\mathcal B_{k-1}-\alpha_k\tau\,\mathcal B_{k-2},
\label{eq:wallis}
\end{equation}
starting from $\mathcal A_{-1}=0$, $\mathcal A_0=\varphi_0$ and $\mathcal B_{-1}=\mathcal B_0=1$.
RAPID runs this recurrence at $\tau=1-\sigma$, so $\mathcal A_k$ and $\mathcal B_k$ are numbers rather than polynomials and each step costs a few arithmetic operations.
Because the truncation after $\alpha_{2k}$ is $[k/k]_{\Phi_{a,p}}$, equation~\eqref{eq:pade-reciprocity} gives $[k/k]_{h_{a,p}}(\tau)=-\mathcal B_{2k}(\tau)/\mathcal A_{2k}(\tau)$ at $\tau=1-\sigma$ for every $k\le n$ in a single pass, and the qd table and the recurrence together cost $O(n^2)$ operations.

\backmatter

\clearpage
\pdfbookmark[0]{Supplementary Information}{supplementary-information}
\vspace*{41pt}
{\parindent0pt\Titlefont Supplementary Information for: Unfolding complex time onto a Riemann surface to infer the fate of nonlinear dynamics\par}
\vspace{24pt}
\setcounter{equation}{0}
\setcounter{figure}{0}
\setcounter{table}{0}
\renewcommand{\theHequation}{S\arabic{equation}}%
\renewcommand{\theHfigure}{S\arabic{figure}}%
\renewcommand{\theHtable}{S\arabic{table}}%
\renewcommand{\theHsection}{S\arabic{section}}%
\addtocontents{toc}{\protect\setcounter{tocdepth}{3}}%

\renewcommand{\figurename}{Supplementary Fig.}%
\renewcommand{\tablename}{Supplementary Table}%
\renewcommand{\refname}{Supplementary References}%
\renewcommand{\theequation}{S\arabic{equation}}%

\tableofcontents
\clearpage
\section*{Supplementary Note 1\\Convergence in capacity of Padé approximants for asymptotic attraction indicators}
\addcontentsline{toc}{section}{Supplementary Note 1. Convergence in capacity of Padé approximants for asymptotic attraction indicators}
\setcounter{section}{0}
\refstepcounter{section}\label{S-note:proof}

\subsection{Notation, assumptions and main results}\label{S-sec:assumptions}\label{S-sec:main}
For a real-analytic autonomous system,
this note proves the convergence in capacity
of the diagonal Padé approximants,
both for the asymptotic attraction indicator of trajectories
converging to an equilibrium over the infinite time horizon
and for its finite-horizon counterpart along general trajectories.

\paragraph*{Notation.}
Throughout this note, $\|\cdot\|$ denotes the standard Euclidean norm
on $\R^d$ or $\C^d$ as well as its induced matrix operator norm,
while $B_s(\xi)$ denotes the open ball of radius $s>0$ centered at $\xi$.
The superscripts $(\cdot)^\T$ and $(\cdot)^\herm$ stand for
the transpose and conjugate transpose, respectively,
and $I_d$ is the $d\times d$ identity matrix.
For Hermitian matrices $M$ and $N$,
we write $M\preceq N$ if $N-M$ is positive semidefinite.
For topological and complex-analytic notation,
$K\Subset G$ denotes a compact subset of the open set $G$,
and $\Chat:=\C\cup\{\infty\}$ denotes the Riemann sphere.

\begin{assumption}\label{S-ass:dyn}
Consider the autonomous dynamical system
\begin{equation}\label{S-eq:ode}
    \frac{\dd x}{\dd t}=f(x),\qquad x(0)=x_0,
\end{equation}
where $f:U\to\R^d$ is a real-analytic vector field on an open set $U\subset\R^d$ and $x_0\in U$.
Suppose that the system admits an equilibrium $x^\ast\in U$ with $f(x^\ast)=0$,
and that the Jacobian matrix $A:=\partial f/\partial x|_{x^\ast}$ is Hurwitz,
i.e., all eigenvalues of $A$ have negative real parts.
\end{assumption}

Let $x(t;x_0)$ denote the real solution of~\eqref{S-eq:ode} with initial condition $x_0\in U$.
The \emph{basin of attraction} of $x^\ast$ in $U$, denoted by $\mathcal A(x^\ast)$,
is the set of all $x_0\in U$ for which $x(t;x_0)$ exists in $U$ for all $t\ge0$ and satisfies
\begin{equation}\label{S-eq:attract}
    \lim_{t\to\infty}x(t;x_0)=x^\ast.
\end{equation}

\paragraph*{Time transformation and asymptotic attraction indicator.}
For $a>0$ and $p>1$, we define the time transformation
\begin{equation}\label{S-eq:tau-map}
    \tau(t):=1-\left(\frac{a}{t+a}\right)^p.
\end{equation}
On the real time axis, $\tau(t)$ is a bijection from $[0,+\infty)$ to $[0,1)$ with $\tau(0)=0$.
The inverse relation $t+a=a(1-\tau)^{-1/p}$ is multivalued, with branch points at $\tau=1$ and $\tau=\infty$.
Choosing the principal branch of the logarithm, denoted by $\operatorname{Log}$, gives a single-valued branch of the inverse time transformation on the cut plane $D:=\C\setminus[1,\infty)$, expressed as
\begin{equation}\label{S-eq:time-maps}
    T_{a,p}(\tau):=
    a\left[\exp\!\left(\frac{-\operatorname{Log}(1-\tau)}{p}\right)-1\right],
    \qquad \tau\in D.
\end{equation}
Denoting the open sector in the complex time plane with vertex at $-a$ and half-angle $\theta$ by
\[
    S_{a,\theta}:=\bigl\{-a+re^{\imag\phi}:r>0,\ |\phi|<\theta\bigr\},
\]
the mapping $T_{a,p}$ is a biholomorphism from the cut plane $D$ onto the unbounded sector $S_{a,\pi/p}$.

Fix a real symmetric positive-definite matrix $M\in\R^{d\times d}$.
For any $x_0\in\mathcal A(x^\ast)\setminus\{x^\ast\}$,
uniqueness of solutions to~\eqref{S-eq:ode} ensures that $x(t;x_0)\ne x^\ast$ for all $t\ge0$.
The \emph{asymptotic attraction indicator}
\begin{equation}\label{S-eq:indicator-t}
    h(t):=\frac{-1}{\bigl(x(t;x_0)-x^\ast\bigr)^\T M\bigl(x(t;x_0)-x^\ast\bigr)},
    \qquad t\ge0,
\end{equation}
is thus well defined, and its transformed counterpart on $[0,1)$ is
\begin{equation}\label{S-eq:indicator}
    h_{a,p}(\tau):=h\bigl(T_{a,p}(\tau)\bigr),
    \qquad 0\le\tau<1.
\end{equation}
For $M=I_d$, the denominator reduces to the squared Euclidean distance.

\begin{definition}[Padé approximants]\label{S-def:pade}
Let $v$ be an analytic germ at $\tau=0$. For non-negative integers $m$ and $n$, the \emph{$[m/n]$ Padé approximant} of $v$ at the origin is defined as the rational function
\[
    [m/n]_v(\tau):=\frac{P_m(\tau)}{Q_n(\tau)},
\]
where the polynomials $P_m$ and $Q_n$, with $\deg P_m\le m$, $\deg Q_n\le n$, and $Q_n\not\equiv0$, satisfy
\begin{equation}\label{S-eq:pade-definition}
    Q_n(\tau)v(\tau)-P_m(\tau)
    =O(\tau^{m+n+1})\quad\text{as }\tau\to0.
\end{equation}
The rational function $[m/n]_v$ is uniquely determined by \eqref{S-eq:pade-definition}, although the polynomial pair $(P_m,Q_n)$ itself is not necessarily unique. In particular, when $m=n$, $[n/n]_v$ is called the \emph{diagonal Padé approximant}.
\end{definition}

\begin{definition}[Logarithmic capacity]\label{S-def:capacity}
For a Borel probability measure $\mu$ with compact support in $\C$, let
$I(\mu):=\iint\ln|z-w|^{-1}\,\dd\mu(z)\,\dd\mu(w)$.
The logarithmic capacity of a set $E\subset\C$ is $\caplog(E):=\sup_{\mu}e^{-I(\mu)}$, where the
supremum is taken over all such $\mu$ supported on a compact subset of $E$
(Definition~5.1.1 of ref.~\citenum{Ransford1995}).
A set $E\subset\Chat$ has zero capacity if its image under a Möbius transformation into $\C$ has
zero capacity.
\end{definition}

Capacity is monotone under inclusion and generalizes length and radius: a segment of length
$\ell$ has capacity $\ell/4$, a disk of radius $r$ has capacity $r$, and countable sets have
capacity zero.
For a set $E\subset\R$, $|E|\le4\,\caplog(E)$
(Theorems~5.1.2(b) and~5.3.2(c) of ref.~\citenum{Ransford1995}),
so a set of vanishing capacity on the real line also has vanishing length.

\begin{definition}[Green function with pole at $0$]\label{S-def:green}
Let $G\subset\Chat$ be a domain with $0\in G$ whose boundary $\partial G$ has positive capacity.
The Green function of $G$ with pole at $0$ is the unique function
$g_G(\cdot,0):G\to(-\infty,\infty]$ such that
\begin{enumerate}[(a)]\renewcommand{\labelenumi}{(\alph{enumi})}
\item $g_G(\cdot,0)$ is harmonic in $G\setminus\{0\}$ and bounded outside each neighborhood of $0$,
\item $g_G(0,0)=\infty$ and $g_G(\tau,0)+\ln|\tau|$ is bounded in a neighborhood of $0$, and
\item $g_G(\tau,0)\to0$ as $\tau\to\zeta$ for every $\zeta\in\partial G$ outside a set of zero capacity.
\end{enumerate}
\end{definition}

The Green function is positive in $G$ and invariant under conformal maps: if $\phi$ maps $G$
conformally onto the open unit disk with $\phi(0)=0$, then $g_G(\tau,0)=-\ln|\phi(\tau)|$.
Its level sets measure how deep a point lies in $G$ as seen from the expansion point $0$, and
$G_G(\tau):=\exp\bigl(-g_G(\tau,0)\bigr)\in(0,1)$ sets the geometric rate of Padé convergence
in Stahl's theorem below.

\begin{definition}[Convergence in capacity]\label{S-def:capacity-convergence}
A sequence of functions $\{u_j\}_{j=1}^{\infty}$ is said to \emph{converge in capacity} to a function $u$ in a domain $G\subset\C$ if, for every $\varepsilon>0$ and every compact subset $K\Subset G$,
\begin{equation}\label{S-eq:capacity-convergence}
    \lim_{j\to\infty}\caplog
    \left\{\tau\in K:
        |u_j(\tau)-u(\tau)|>\varepsilon
    \right\}=0.
\end{equation}
\end{definition}

\begin{maintheorem}\label{S-thm:main}
Let the system $\dot{x}=f(x)$ satisfy Assumption~\ref{S-ass:dyn}.
For any $x_0\in\mathcal A(x^\ast)\setminus\{x^\ast\}$,
there exist $a_0>0$ and $p_0>1$
such that for any $a\in(0,a_0]$ and every $p\ge p_0$,
the diagonal Padé approximant $[n/n]_{h_{a,p}}$
of $h_{a,p}$ in~\eqref{S-eq:indicator}
converges in capacity to $h_{a,p}$ on $[0,1)$ as $n\to\infty$,
in the sense that for every $\sigma\in(0,1)$ and $\varepsilon>0$,
\begin{equation}\label{S-eq:h-capacity}
    \lim_{n\to\infty}\caplog
    \left\{\tau\in[0,1-\sigma]:
        \bigl|[n/n]_{h_{a,p}}(\tau)-h_{a,p}(\tau)\bigr|
        >\varepsilon
    \right\}=0.
\end{equation}
\end{maintheorem}

Theorem~\ref{S-thm:main} establishes the convergence of Padé approximants
solely for trajectories converging to the equilibrium $x^\ast$.
This restriction stems from the fact that the proof relies on
the favorable asymptotic behavior of converging trajectories
and the Hurwitz property of $A=\partial f/\partial x|_{x^\ast}$
to construct an unbounded sectorial domain of holomorphy extending to infinity.
For a general trajectory that fails to converge to $x^\ast$,
whether by approaching a periodic orbit, exhibiting chaotic dynamics, or diverging,
complex-time singularities may either occur directly on the positive real time axis
or remain within a bounded distance from it as $t\to\infty$,
thereby obstructing any unbounded sectorial domain of analyticity
covering the infinite time horizon.

From an analytic perspective, this possible obstruction naturally suggests
restricting the domain construction to a finite time horizon $[0,L)$.
Although asymptotic convergence to $x^\ast$ is an infinite-horizon property,
Lyapunov stability theory reduces its verification to a finite-time problem.
Specifically, since the equilibrium $x^\ast$ is locally asymptotically stable,
it admits a known neighborhood $\mathcal N\subset\mathcal A(x^\ast)$
contained in its basin of attraction.
Consequently, a trajectory starting from $x_0\in U\setminus\{x^\ast\}$
exists globally and converges to $x^\ast$ as $t\to\infty$
if and only if it enters $\mathcal N$ at some finite time.
Equivalently, $x_0\notin\mathcal A(x^\ast)$ if and only if
the trajectory never enters $\mathcal N$ over its entire maximal interval of existence.
Determining whether a trajectory enters $\mathcal N$ within finite time horizons $[0,L)$
therefore provides a rigorous basis for characterizing asymptotic attraction.

\paragraph*{Finite-horizon time transformation.}
For a general initial state $x_0\in U\setminus\{x^\ast\}$,
let $[0,T_{\max}(x_0))$ with $T_{\max}(x_0)\in(0,\infty]$ denote
the maximal forward interval of existence in $U$ for the solution $x(t;x_0)$.
Given a finite horizon $L\in(0,T_{\max}(x_0))$,
we build upon $T_{a,p}$ in~\eqref{S-eq:time-maps} to define
the finite-horizon time transformation on $D$ by
\begin{equation}\label{S-eq:finite-time-maps}
    T_{a,p}^{(L)}(\tau)
    :=\frac{L\,T_{a,p}(\tau)}{L+a+T_{a,p}(\tau)},
    \qquad \tau\in D.
\end{equation}
On the real time axis, $T_{a,p}^{(L)}$ is a bijection from $[0,1)$ to $[0,L)$ with $T_{a,p}^{(L)}(0)=0$.
In the complex time plane, whereas $T_{a,p}$ is a biholomorphism from $D$ onto the unbounded sector $S_{a,\pi/p}$,
$T_{a,p}^{(L)}$ maps $D$ biholomorphically onto a bounded domain contained in $S_{a,\pi/p}\cap B_{L+a}(-a)$ and satisfies
\begin{equation}\label{S-eq:limit-time-maps}
    \lim_{L\to+\infty}T_{a,p}^{(L)}(\tau)=T_{a,p}(\tau),
    \qquad \tau\in D.
\end{equation}
Since uniqueness of solutions ensures that $x(t;x_0)\ne x^\ast$ for all $t\in[0,T_{\max}(x_0))$,
replacing $T_{a,p}$ in~\eqref{S-eq:indicator} with $T_{a,p}^{(L)}$
yields a well-defined finite-horizon indicator $h_{a,p}^{(L)}(\tau):=h\bigl(T_{a,p}^{(L)}(\tau)\bigr)$ on $[0,1)$.

\begin{maintheorem}\label{S-thm:finite-time}
Let the system $\dot{x}=f(x)$ satisfy Assumption~\ref{S-ass:dyn}.
For any $x_0\in U\setminus\{x^\ast\}$ and any $L\in(0,T_{\max}(x_0))$,
there exist $a_0>0$ and $p_0>1$
such that for any $a\in(0,a_0]$ and every $p\ge p_0$,
the diagonal Padé approximant $[n/n]_{h_{a,p}^{(L)}}$
of the finite-horizon indicator $h_{a,p}^{(L)}$
converges in capacity to $h_{a,p}^{(L)}$ on $[0,1)$ as $n\to\infty$,
in the sense that for every $\sigma\in(0,1)$ and $\varepsilon>0$,
\begin{equation}\label{S-eq:h-finite-capacity}
    \lim_{n\to\infty}\caplog
    \left\{\tau\in[0,1-\sigma]:
        \bigl|[n/n]_{h_{a,p}^{(L)}}(\tau)-h_{a,p}^{(L)}(\tau)\bigr|
        >\varepsilon
    \right\}=0.
\end{equation}
\end{maintheorem}

\begin{remark}\label{S-rem:relaxed}
The holomorphy of the complexified trajectory throughout the sector $S_{a,\pi/p}$ assumed in Theorems~\ref{S-thm:main} and~\ref{S-thm:finite-time} can be relaxed.
It suffices that the indicator $h_{a,p}$ or $h_{a,p}^{(L)}$ admits a single-valued analytic continuation to $D$ outside a compact set of zero logarithmic capacity,
since such a set can be absorbed into the exceptional set $E_0$ of Stahl's convergence theorem.
This admits, for example, isolated poles or isolated essential singularities of the complexified trajectory inside the sector,
but not branch points on the principal sheet.
\end{remark}

\begin{remark}\label{S-rem:hurwitz-relaxation}
Because the proof of Theorem~\ref{S-thm:finite-time} over a finite horizon $[0,L)$
relies only on the real-analyticity of $f$ and the fact that
the trajectory $x(t;x_0)$ remains bounded away from $x^\ast$
on compact subintervals of $[0,L)$,
the Hurwitz condition on $A=\partial f/\partial x|_{x^\ast}$ in Assumption~\ref{S-ass:dyn}
is not required for Theorem~\ref{S-thm:finite-time}.
\end{remark}

\subsection{Mathematical preliminaries}\label{S-sec:preliminaries}
We first recall two standard results for ordinary differential equations on $\C^d\cong\R^{2d}$.
Lemma~\ref{S-prop:invariance-completeness} follows from the monotonicity of $V$ along trajectories and the compact-set continuation criterion in Corollary~2.15 of ref.~\citenum{Teschl2012},
while Lemma~\ref{S-prop:smooth-dependence} follows from Theorem~6.1 of the same reference by treating parameters as constant state variables.

\begin{prelimlemma}[Positive invariance and forward completeness]\label{S-prop:invariance-completeness}
Let $G\subset\C^d$ be open, $g:G\to\C^d$ locally Lipschitz, and
$V\in C^1(G,\R)$ be non-increasing along every solution $z(t)$ of $\dot z=g(z)$ in $G$, that is, $\frac{\dd}{\dd t}V\bigl(z(t)\bigr)\le0$.
If $K_c:=\{z\in G:V(z)\le c\}\Subset G$ for some $c\in\R$,
then every solution of $\dot z=g(z)$ starting in $K_c$
exists for all $t\ge0$ and remains in $K_c$.
\end{prelimlemma}

\begin{prelimlemma}[$C^k$ dependence on parameters]\label{S-prop:smooth-dependence}
Let $G\subset\C^d$ and $\Lambda\subset\R^m$ be open sets, $z_0\in G$, $k\ge1$ be an integer,
and $F\in C^k(G\times\Lambda,\C^d)$.
For each $\lambda\in\Lambda$, let $z(\cdot,\lambda)$ denote the unique maximal solution
of $\dot{z}=F(z,\lambda)$ with $z(0,\lambda)=z_0$,
defined on its maximal open interval of existence $I_\lambda$ containing $0$.
Then the domain $\mathcal W:=\{(t,\lambda)\in\R\times\Lambda:t\in I_\lambda\}$ is open in $\R\times\Lambda$,
and the solution map $(t,\lambda)\mapsto z(t,\lambda)$ is jointly $C^k$ on $\mathcal W$.
\end{prelimlemma}

We next turn to rational approximation.
A classical form of the following reciprocity identity for diagonal Padé approximants
can be found in Theorem~1.5.1 of ref.~\citenum{BakerGravesMorris1996}.
To accommodate the general setting of Definition~\ref{S-def:pade} where $Q_n(0)=0$ is permitted,
we provide a brief proof below.

\begin{prelimlemma}[Reciprocity of diagonal Padé approximants]\label{S-prop:reciprocal}
Let $v$ be an analytic germ at $\tau=0$ with $v(0)\ne0$.
Then for every integer $n\ge0$, the diagonal Padé approximants at the origin satisfy
\begin{equation}\label{S-eq:reciprocal}
    [n/n]_{1/v}=\frac1{[n/n]_v}.
\end{equation}
\end{prelimlemma}

\begin{proof}
By Definition~\ref{S-def:pade}, for each $n\ge0$, there exist polynomials $P_n$ and $Q_n$
with $\deg P_n,\deg Q_n\le n$ and $Q_n\not\equiv0$ such that
$Q_n(\tau)v(\tau)-P_n(\tau)=O(\tau^{2n+1})$ as $\tau\to0$.
Since $v(0)\ne0$ and $\deg Q_n\le n$, $Q_n(\tau)v(\tau)$ vanishes at $\tau=0$
to order at most $n$, so $P_n\not\equiv0$.
Moreover, $1/v$ is holomorphic near $\tau=0$, which gives
$P_n(\tau)(1/v(\tau))-Q_n(\tau)=(P_n(\tau)-Q_n(\tau)v(\tau))/v(\tau)=O(\tau^{2n+1})$ as $\tau\to0$.
Thus $(Q_n,P_n)$ satisfies~\eqref{S-eq:pade-definition} for $1/v$,
and uniqueness yields $[n/n]_{1/v}=Q_n/P_n=1/[n/n]_v$.
\end{proof}

Finally, we state the origin-centered formulation of Stahl's convergence theorem,
adapted from Theorem~1.7 in ref.~\citenum{Stahl1997}.

\begin{adaptedtheorem}\hypertarget{thm:stahl-origin}{}
Let $G\subset\C$ be a domain with $0\in G$ whose complement $\Gamma:=\Chat\setminus G$ is of the form
\begin{equation}\label{S-eq:symmetric-complement}
    \Gamma=E_0\cup\bigcup_{j\in\mathcal J}\Gamma_j,
\end{equation}
where $E_0\subset\Chat\setminus\{0\}$ is a compact set with $\caplog(E_0)=0$,
the $\Gamma_j$, $j\in\mathcal J$, are pairwise disjoint open analytic arcs,
and $\bigcup_{j\in\mathcal J}\Gamma_j\ne\varnothing$.
Suppose further that the Green function $g_G(\tau,0)$ possesses the symmetry property
\begin{equation}\label{S-eq:symmetric-green}
    \frac{\partial}{\partial n_+}g_G(\tau,0)
    =\frac{\partial}{\partial n_-}g_G(\tau,0)
    \qquad \text{for all }\tau\in\Gamma_j,\quad j\in\mathcal J,
\end{equation}
where $\partial/\partial n_+$ and $\partial/\partial n_-$ denote
the normal derivatives from both sides of the arcs $\Gamma_j$.
Assume that
\begin{enumerate}[(iii)]\renewcommand{\labelenumi}{(\roman{enumi})}
\item $v$ is a function analytic and single-valued in $G$,
\item there exists a compact set $E_1\subseteq\Gamma$ with $\caplog(E_1)=0$
such that $v$ has a continuous extension to every $\tau\in\partial G\setminus E_1$
from both sides of the arcs $\Gamma_j$, and
\item the jump functions $v_+(\tau)-v_-(\tau)$,
where $v_+$ and $v_-$ denote the boundary values of $v$ from both sides of the arc $\Gamma_j$,
are continuous and different from zero on $\Gamma_j\setminus E_1$, $j\in\mathcal J$.
\end{enumerate}
Then the sequence $\{[n/n]_v\}$ of diagonal Padé approximants of $v$ at $\tau=0$
converges in capacity to $v$ in $G$.
Moreover, for every compact set $K\Subset G\setminus\{0\}$ and every $\varepsilon>0$,
\begin{equation}\label{S-eq:stahl-rate-upper}
    \lim_{n\to\infty}\caplog
    \left\{\tau\in K:\bigl|v(\tau)-[n/n]_v(\tau)\bigr|>\bigl(G_G(\tau)+\varepsilon\bigr)^{2n}\right\}=0,
\end{equation}
and for every $0<\varepsilon<\min_{\tau\in K}G_G(\tau)$,
\begin{equation}\label{S-eq:stahl-rate-lower}
    \lim_{n\to\infty}\caplog
    \left\{\tau\in K:\bigl|v(\tau)-[n/n]_v(\tau)\bigr|<\bigl(G_G(\tau)-\varepsilon\bigr)^{2n}\right\}=0.
\end{equation}
\end{adaptedtheorem}

Theorem~1.7 in ref.~\citenum{Stahl1997} is originally formulated for
expansions at $z=\infty$.
Under the Möbius inversion $\iota(\tau)=1/\tau$, let
$\widetilde G:=\iota(G)\subset\Chat$ and
$\widetilde v(z):=v(1/z)$.
Since $0\in G$, we have $\infty\in\widetilde G$.

The complement of $\widetilde G$ has the decomposition
\[
    \Chat\setminus\widetilde G
    =\iota(E_0)\cup
    \bigcup_{j\in\mathcal J}\iota(\Gamma_j).
\]
Möbius inversion preserves compact polar sets and analytic arcs.
Moreover, the Green functions satisfy
\[
    g_{\widetilde G}(z,\infty)=g_G(1/z,0).
\]
Their normal derivatives on corresponding sides of each arc
differ by the same positive conformal factor, so the symmetry
property~\eqref{S-eq:symmetric-green} is preserved.
The single-valued holomorphy of $v$, its continuous two-sided
boundary values, and the nonvanishing jump conditions are also
preserved under inversion, with the two sides possibly interchanged.
Consequently, $\widetilde G$ and $\widetilde v$ satisfy all
hypotheses of Theorem~1.7 in ref.~\citenum{Stahl1997}.

With $m=n$ in~\eqref{S-eq:pade-definition},
the substitution $\tau=1/z$ gives
\[
    Q_n(1/z)\widetilde v(z)-P_n(1/z)
    =O(z^{-2n-1}),\qquad z\to\infty.
\]
This is precisely the diagonal case of equation~(1.3) in
Definition~1.1 of ref.~\citenum{Stahl1997}.
Uniqueness of the rational approximant therefore yields
\[
    [n/n]_{\widetilde v}^{\infty}(z)
    =\frac{P_n(1/z)}{Q_n(1/z)}
    =[n/n]_v(1/z).
\]
The rate statements~\eqref{S-eq:stahl-rate-upper} and~\eqref{S-eq:stahl-rate-lower}
are the limits in equations~(1.9) and (1.10) asserted in Theorem~1.7 of ref.~\citenum{Stahl1997} with $m_j=n_j=n$,
transferred through $g_{\widetilde G}(z,\infty)=g_G(1/z,0)$.

Since Möbius inversion preserves convergence in capacity on
compact subsets $K\Subset G\setminus\{0\}$,
the conclusion holds in $G\setminus\{0\}$.

For a compact subset $K\Subset G$ containing $0$,
choose $R>0$ such that $K\subset\overline{B_R(0)}$.
By equation~(2.57) of ref.~\citenum{Stahl1997},
any compact sets $A,B\subset\overline{B_R(0)}$ satisfy
\[
    \caplog(A\cup B)
    \le
    \sqrt{2R\max\{\caplog A,\caplog B\}}.
\]
Fix $\varepsilon>0$ and define
\[
    A_n:=
    \left\{
    \tau\in K:
    \left|[n/n]_v(\tau)-v(\tau)\right|
    \ge\varepsilon
    \right\},
\]
where the approximation error is taken as $+\infty$
at the poles of $[n/n]_v$.
For $0<r<R$, apply the above bound to
$A_n\cap\{|\tau|\ge r\}$ and
$A_n\cap\overline{B_r(0)}$.
Convergence in capacity away from the origin and
$\caplog(\overline{B_r(0)})=r$ yield
\[
    \limsup_{n\to\infty}\caplog(A_n)
    \le\sqrt{2Rr}.
\]
Letting $r\to0$ proves convergence in capacity on $K$,
and hence throughout $G$.

\subsection{Auxiliary lemmas}\label{S-sec:lemmas}
Since $f$ is real-analytic on $U$, it admits a holomorphic extension
$\widetilde f:\Omega\to\C^d$ on a complex open neighborhood $\Omega\subset\C^d$ of $U$
such that $\widetilde f|_U=f$.
Throughout the remainder of this note, we fix such a pair $(\Omega,\widetilde f)$.

\begin{lemma}\label{S-lem:local}
Let $f$ satisfy Assumption~\ref{S-ass:dyn}. For any $x_0\in\mathcal A(x^\ast)$,
there exist $\theta_\ast\in(0,\pi/2)$ and a compact set $\mathcal K\Subset\Omega$
such that for every $\phi\in[-\theta_\ast,\theta_\ast]$,
the rotated initial value problem
\begin{equation}\label{S-eq:rotated-system}
    \frac{\partial\xi}{\partial r}(r,\phi;x_0)
    =e^{\imag\phi}\widetilde f\bigl(\xi(r,\phi;x_0)\bigr),
    \qquad \xi(0,\phi;x_0)=x_0,
\end{equation}
admits a unique solution $\xi(r,\phi;x_0)$ for all $r\ge0$ satisfying
$\xi(r,\phi;x_0)\in\mathcal K$.
\end{lemma}

\begin{proof}
Since $A=\partial\widetilde f/\partial z|_{x^\ast}$ is Hurwitz, the Lyapunov equation $A^\herm P+PA=-I_d$
admits a unique Hermitian positive definite solution $P\succ0$.
Define $V(z):=(z-x^\ast)^\herm P(z-x^\ast)$ and $M(\phi):=e^{-\imag\phi}A^\herm P+e^{\imag\phi}PA$.
By continuity and $M(0)=-I_d$, there exists $\theta_{\loc}\in(0,\pi/2)$ such that
\[
    M(\phi)\preceq-\frac12 I_d
    \qquad\text{for all }|\phi|\le\theta_{\loc}.
\]

Since $\widetilde f$ is holomorphic at $x^\ast$ with $\widetilde f(x^\ast)=0$ and $\partial\widetilde f/\partial z|_{x^\ast}=A$,
there exist $\rho_0>0$ with $\overline{B_{\rho_0}(x^\ast)}\subset\Omega$ and $C>0$ such that
$\widetilde f(z)=A(z-x^\ast)+R(z)$ satisfies $\|R(z)\|\le C\|z-x^\ast\|^2$ for all $z\in B_{\rho_0}(x^\ast)$.
Choose $\rho\in(0,\rho_0]$ sufficiently small such that $2C\|P\|\rho\le 1/4$.
Then for all $|\phi|\le\theta_{\loc}$ and all $z\in B_\rho(x^\ast)$,
the derivative of $V$ along a solution $z(t)$ of $\dot z=F(z,\phi)$ with $F(z,\phi):=e^{\imag\phi}\widetilde f(z)$ satisfies, at $z(t)=z$,
\begin{align}\label{S-eq:local-uniform-decay}
    \frac{\dd}{\dd t}V\bigl(z(t)\bigr)
    &=2\operatorname{Re}\!\left[
        (z-x^\ast)^\herm P e^{\imag\phi}
        \bigl(A(z-x^\ast)+R(z)\bigr)
      \right]\nonumber\\
    &=(z-x^\ast)^\herm M(\phi)(z-x^\ast)
      +2\operatorname{Re}\!\left(
        e^{\imag\phi}(z-x^\ast)^\herm PR(z)
      \right)\nonumber\\
    &\le-\frac12\|z-x^\ast\|^2
      +2C\|P\|\|z-x^\ast\|^3\nonumber\\
    &\le-\frac14\|z-x^\ast\|^2\le0.
\end{align}
Choosing $c\in(0,\lambda_{\min}(P)\rho^2)$, the ellipsoid $\mathcal E:=\{z\in\C^d:V(z)\le c\}\Subset B_\rho(x^\ast)$
is therefore positively invariant and forward complete for~\eqref{S-eq:rotated-system}
for every $|\phi|\le\theta_{\loc}$ by Lemma~\ref{S-prop:invariance-completeness} with $G=B_\rho(x^\ast)$.

For a fixed $x_0\in\mathcal A(x^\ast)$, let $\xi(r,\phi):=\xi(r,\phi;x_0)$.
When $\phi=0$, $\xi(r,0)=x(r;x_0)\to x^\ast\in\operatorname{int}\mathcal E$ as $r\to\infty$,
so there exists $t_{\mathrm{ent}}>0$ such that $\xi(t_{\mathrm{ent}},0)\in\operatorname{int}\mathcal E$.

Since $(z,\phi)\mapsto e^{\imag\phi}\widetilde f(z)$ is smooth on $\Omega\times\R$,
Lemma~\ref{S-prop:smooth-dependence} gives $\theta_\ast\in(0,\theta_{\loc}]$
such that for all $|\phi|\le\theta_\ast$, the solution $\xi(r,\phi)$ exists on $[0,t_{\mathrm{ent}}]$
with $\xi(t_{\mathrm{ent}},\phi)\in\operatorname{int}\mathcal E$.
The positive invariance and forward completeness of $\mathcal E$ then ensure that $\xi(r,\phi)$ extends to all $r\ge0$
and remains in the compact set
$\mathcal K:=\xi\bigl([0,t_{\mathrm{ent}}]\times[-\theta_\ast,\theta_\ast]\bigr)\cup\mathcal E\Subset\Omega$.
\end{proof}

\begin{lemma}\label{S-lem:sector}
Let $f$ satisfy Assumption~\ref{S-ass:dyn}. For any $x_0\in\mathcal A(x^\ast)$,
there exist $a_0>0$ and $\theta_0\in(0,\pi/2)$
such that the real trajectory $x(t;x_0)$ admits a bounded, single-valued holomorphic extension
$X:S_{a_0,\theta_0}\to\Omega$ satisfying
\begin{equation}\label{S-eq:sector-extension}
    X(t)=x(t;x_0)\quad\text{for all }t\ge0,
    \qquad
    \sup_{t\in S_{a_0,\theta_0}}\|X(t)\|<\infty.
\end{equation}
\end{lemma}

\begin{proof}
By local existence and uniqueness, the real solution $x(t;x_0)$ extends backward in time
to $[-a_0,0]$ in $U$ for some $a_0>0$, with $x_-:=x(-a_0;x_0)\in\mathcal A(x^\ast)$.
Applying Lemma~\ref{S-lem:local} to $x_-$ yields $\theta_0\in(0,\pi/2)$ and a compact set $\mathcal K\Subset\Omega$
such that the unique solution $\xi(r,\phi):=\xi(r,\phi;x_-)$ of~\eqref{S-eq:rotated-system} with initial state $x_-$
exists for all $r\ge0$ and $|\phi|\le\theta_0$, takes values in $\mathcal K$,
and satisfies $\xi(r,0)=x(r-a_0;x_0)$ for all $r\ge0$.

Since $(z,\phi)\mapsto e^{\imag\phi}\widetilde f(z)$ is smooth on $\Omega\times\R$,
Lemma~\ref{S-prop:smooth-dependence} with $k=2$ ensures that
$(r,\phi)\mapsto\xi(r,\phi)$ is jointly $C^2$ on an open neighborhood of $[0,\infty)\times(-\theta_0,\theta_0)$.
On $[0,\infty)\times(-\theta_0,\theta_0)$, define
\[
    W(r,\phi):=\frac{\partial\xi}{\partial\phi}(r,\phi),
    \qquad
    Z(r,\phi):=\imag r\frac{\partial\xi}{\partial r}(r,\phi).
\]
Since $\widetilde f$ is holomorphic, its Jacobian $\partial\widetilde f/\partial z$ is complex linear.
Differentiating $\partial\xi/\partial r=e^{\imag\phi}\widetilde f(\xi)$ with respect to $\phi$,
commuting mixed partial derivatives $\partial^2\xi/\partial r\,\partial\phi=\partial^2\xi/\partial\phi\,\partial r$,
and using $\xi(0,\phi)\equiv x_-$ shows that $W$ satisfies the linear initial value problem
\begin{equation}\label{S-eq:sector-angular-variation}
    \frac{\partial W}{\partial r}
    =\imag e^{\imag\phi}\widetilde f(\xi)
     +e^{\imag\phi}\frac{\partial\widetilde f}{\partial z}\Big|_{\xi}W,
    \qquad W(0,\phi)=0.
\end{equation}
On the other hand, differentiating $Z(r,\phi)=\imag r e^{\imag\phi}\widetilde f\bigl(\xi(r,\phi)\bigr)$
directly with respect to $r$ gives
\[
    \frac{\partial Z}{\partial r}
    =\imag e^{\imag\phi}\widetilde f(\xi)
     +\imag r e^{\imag\phi}\frac{\partial\widetilde f}{\partial z}\Big|_{\xi}\frac{\partial\xi}{\partial r}
    =\imag e^{\imag\phi}\widetilde f(\xi)
     +e^{\imag\phi}\frac{\partial\widetilde f}{\partial z}\Big|_{\xi}Z,
    \qquad Z(0,\phi)=0.
\]
For each fixed $\phi\in(-\theta_0,\theta_0)$, uniqueness of solutions to this linear initial value problem
implies $W(r,\phi)=Z(r,\phi)$ for all $r\ge0$, so that $\xi$ satisfies the polar Cauchy--Riemann equation
\begin{equation}\label{S-eq:sector-angular-compatibility}
    \frac{\partial\xi}{\partial\phi}(r,\phi)
    =\imag r\frac{\partial\xi}{\partial r}(r,\phi),
    \qquad \forall\, r\ge0,\quad \forall\,\phi\in(-\theta_0,\theta_0).
\end{equation}

Every $t\in S_{a_0,\theta_0}$ can be written uniquely in shifted polar coordinates as $t=-a_0+re^{\imag\phi}$
with $r=|t+a_0|>0$ and $\phi=\operatorname{Arg}(t+a_0)\in(-\theta_0,\theta_0)$.
Defining the single-valued mapping $X:S_{a_0,\theta_0}\to\Omega$ by
\begin{equation}\label{S-eq:sector-ray-definition}
    X(-a_0+re^{\imag\phi}):=\xi(r,\phi),
    \qquad r>0,\quad |\phi|<\theta_0,
\end{equation}
the $C^2$ regularity of $\xi$ and the polar Cauchy--Riemann equation~\eqref{S-eq:sector-angular-compatibility}
ensure that $X$ is holomorphic on $S_{a_0,\theta_0}$.
Moreover, for every real $t\ge0$, setting $r=t+a_0>0$ and $\phi=0$ gives $X(t)=\xi(t+a_0,0)=x(t;x_0)$,
and $X(S_{a_0,\theta_0})\subset\mathcal K$ yields $\sup_{t\in S_{a_0,\theta_0}}\|X(t)\|\le\max_{z\in\mathcal K}\|z\|<\infty$.
\end{proof}

\begin{lemma}\label{S-lem:cut-plane-symmetry}
The cut plane $D$ satisfies the domain and Green function
symmetry conditions~\eqref{S-eq:symmetric-complement} and~\eqref{S-eq:symmetric-green}.
\end{lemma}

\begin{proof}
The complement $\Chat\setminus D$ admits the decomposition~\eqref{S-eq:symmetric-complement}
with the compact set $E_0:=\{1,\infty\}$ satisfying $\caplog(E_0)=0$
and a single open analytic arc $\Gamma_1:=(1,\infty)$.

Moreover, since $\tau\mapsto(1-\sqrt{1-\tau})/(1+\sqrt{1-\tau})$
with $\sqrt{1-\tau}:=\exp\bigl(\tfrac{1}{2}\operatorname{Log}(1-\tau)\bigr)$
maps $D$ conformally onto the open unit disk and fixes the origin,
the Green function of $D$ with pole at $\tau=0$ is given explicitly by
\begin{equation}\label{S-eq:green-explicit}
    g_D(\tau,0)
    =\ln\left|\frac{1+\sqrt{1-\tau}}{1-\sqrt{1-\tau}}\right|,
    \qquad \tau\in D\setminus\{0\}.
\end{equation}
Then $g_D(\overline{\tau},0)=g_D(\tau,0)$ directly yields~\eqref{S-eq:symmetric-green} on $\Gamma_1$.
\end{proof}

\subsection{Proofs of the main results}\label{S-sec:proof}
\begin{proof}[\normalfont\bfseries Proof of Theorem~\ref{S-thm:main}]
Fix any $x_0\in\mathcal A(x^\ast)\setminus\{x^\ast\}$.
By Lemma~\ref{S-lem:sector}, there exist $a_0>0$ and $\theta_0\in(0,\pi/2)$
such that the real trajectory $x(t;x_0)$ admits a bounded, single-valued holomorphic extension
\[
    X:S_{a_0,\theta_0}\longrightarrow\Omega,
    \qquad X(t)=x(t;x_0)\quad\text{for all }t\ge0.
\]
Choose $p_0>\pi/\theta_0$.
Throughout the proof, we fix $a\in(0,a_0]$ and $p\ge p_0$.

\proofstep{1}{Holomorphy and boundedness of the complexified squared distance}
Since $0<a\le a_0$ and $\pi/p\le\pi/p_0<\theta_0$, the biholomorphism
$T_{a,p}$ in~\eqref{S-eq:time-maps} maps $D$ onto $S_{a,\pi/p}\subset S_{a_0,\theta_0}$
with $T_{a,p}(0)=0$, so the composite mapping $X\circ T_{a,p}:D\to\Omega$ is single-valued and
holomorphic on $D$.

Thus, the complexified weighted squared distance function
\begin{equation}\label{S-eq:proof-Phi}
    \Phi_{a,p}(\tau):=\bigl(X(T_{a,p}(\tau))-x^\ast\bigr)^\T
     M\bigl(X(T_{a,p}(\tau))-x^\ast\bigr),
    \qquad \tau\in D,
\end{equation}
is single-valued and holomorphic in $D$, and bounded by $\vert{}\Phi_{a,p}(\tau)\vert{}\le\Vert{}M\Vert{}\,\Vert{}X(T_{a,p}(\tau))-x^\ast\Vert{}^2\le\Vert{}M\Vert{}B^2$,
where $B:=\sup_{t\in S_{a_0,\theta_0}}\Vert{}X(t)-x^\ast\Vert{}<\infty$ by Lemma~\ref{S-lem:sector}.

For $\tau\in[0,1)$, since $T_{a,p}(\tau)\ge0$ and $X(T_{a,p}(\tau))=x(T_{a,p}(\tau);x_0)\in\R^d$,
uniqueness of solutions to~\eqref{S-eq:ode} implies
\[
    \Phi_{a,p}(\tau)=\bigl(x(T_{a,p}(\tau);x_0)-x^\ast\bigr)^\T M\bigl(x(T_{a,p}(\tau);x_0)-x^\ast\bigr)=\frac{-1}{h_{a,p}(\tau)}.
\]
In particular, $\Phi_{a,p}(0)\ge\lambda_{\min}(M)\|x_0-x^\ast\|^2>0$, whereas $\lim_{\tau\to 1^-}\Phi_{a,p}(\tau)\le\|M\|\lim_{t\to\infty}\|x(t;x_0)-x^\ast\|^2=0$,
so $\Phi_{a,p}$ is non-constant in $D$ and $h_{a,p}=-1/\Phi_{a,p}$ extends~\eqref{S-eq:indicator} meromorphically to $D$
while remaining holomorphic near $\tau=0$.

\proofstep{2}{Boundary jump across the cut}
As $\tau\in D$ approaches any $u\in\Gamma_1=(1,\infty)$ from the upper and lower half-planes,
$T_{a,p}(\tau)$ converges to the boundary values
\begingroup
\postdisplaypenalty=10000
\begin{equation}\label{S-eq:time-boundary}
    t_\pm(u):=-a+a(u-1)^{-1/p}e^{\pm\imag\pi/p}\in S_{a_0,\theta_0},
\end{equation}
since $0<a\le a_0$ and $\pi/p<\theta_0$.
\par\endgroup

Since $\operatorname{Log}(1-\tau)$ continues holomorphically across $\Gamma_1$ from both half-planes
with boundary values $\ln(u-1)\mp\imag\pi$, and since $X$ is holomorphic in a neighborhood of $t_\pm(u)\in S_{a_0,\theta_0}$,
$\Phi_{a,p}$ extends holomorphically across $\Gamma_1$ from both sides.
In particular, $\Phi_{a,p}$ admits real-analytic boundary values on $\Gamma_1$ given by
\begin{equation}\label{S-eq:Phi-boundary}
    \Phi_{a,p}^{\pm}(u)
    :=\lim_{\eta\rightarrow0^+}\Phi_{a,p}(u\pm\imag\eta)
    =\bigl(X(t_\pm(u))-x^\ast\bigr)^\T
     M\bigl(X(t_\pm(u))-x^\ast\bigr),
    \qquad u\in\Gamma_1.
\end{equation}

Consequently, the jump function $J(u):=\Phi_{a,p}^{+}(u)-\Phi_{a,p}^{-}(u)$ is real-analytic on $\Gamma_1$.
If $J\equiv0$ on $\Gamma_1$, then $\Phi_{a,p}$ would extend holomorphically across $\Gamma_1$ to a function on $\C\setminus\{1\}$
bounded by $\|M\|B^2$, which must be constant by Riemann's removable singularity theorem and Liouville's theorem,
contradicting Step~1.
Thus $J\not\equiv0$, so its zero set $Z_J:=\{u\in\Gamma_1:J(u)=0\}$ is discrete in $\Gamma_1$ and at most countable.
Hence $E_J:=Z_J\cup\{1,\infty\}\subset\Chat\setminus D$ is a countable compact set with $\caplog(E_J)=0$ and
\begin{equation}\label{S-eq:jump-exception}
    \Phi_{a,p}^{+}(u)-\Phi_{a,p}^{-}(u)\ne0
    \qquad \text{for all }u\in\Gamma_1\setminus E_J.
\end{equation}

\proofstep{3}{Convergence in capacity for the complexified squared distance}
By Lemma~\ref{S-lem:cut-plane-symmetry} and Steps~1 and~2,
$D$ and $\Phi_{a,p}$ satisfy all assumptions of \hyperlink{thm:stahl-origin}{Stahl's convergence theorem} with $E_1=E_J$.
Therefore, the diagonal Padé approximant $R_n:=[n/n]_{\Phi_{a,p}}$ of $\Phi_{a,p}$ at $\tau=0$
converges in capacity to $\Phi_{a,p}$ in $D$; that is, for every compact subset $K\Subset D$ and every $\delta>0$,
\begin{equation}\label{S-eq:proof-Phi-capacity}
    \lim_{n\to\infty}\caplog
    \left\{\tau\in K:\bigl|R_n(\tau)-\Phi_{a,p}(\tau)\bigr|>\delta\right\}=0.
\end{equation}

\proofstep{4}{Convergence in capacity for the indicator $h_{a,p}$}
Since $\Phi_{a,p}(0)>0$, Definition~\ref{S-def:pade} and Lemma~\ref{S-prop:reciprocal} yield
\[
    [n/n]_{h_{a,p}}=[n/n]_{1/(-\Phi_{a,p})}=\frac{1}{[n/n]_{-\Phi_{a,p}}}=\frac{-1}{R_n}.
\]
Fix $\sigma\in(0,1)$ and set $K:=[0,1-\sigma]\Subset D$.
Because $\Phi_{a,p}$ is continuous and strictly positive on the compact interval $K$,
we have $m_K:=\min_{\tau\in K}\Phi_{a,p}(\tau)>0$.
For any given $\varepsilon>0$, choose $\delta:=\min\{m_K/2,\,\varepsilon m_K^2/2\}>0$.
Whenever $\tau\in K$ satisfies $|R_n(\tau)-\Phi_{a,p}(\tau)|\le\delta$,
it follows that $|R_n(\tau)|\ge\Phi_{a,p}(\tau)-\delta\ge m_K/2>0$, and hence
\[
    \bigl|[n/n]_{h_{a,p}}(\tau)-h_{a,p}(\tau)\bigr|
    =\left|\frac{-1}{R_n(\tau)}+\frac{1}{\Phi_{a,p}(\tau)}\right|
    =\frac{|R_n(\tau)-\Phi_{a,p}(\tau)|}{|R_n(\tau)|\,\Phi_{a,p}(\tau)}
    \le\frac{2\delta}{m_K^2}\le\varepsilon.
\]
Taking the contrapositive gives the set inclusion
\[
    \left\{\tau\in K:\bigl|[n/n]_{h_{a,p}}(\tau)-h_{a,p}(\tau)\bigr|>\varepsilon\right\}
    \subset
    \left\{\tau\in K:\bigl|R_n(\tau)-\Phi_{a,p}(\tau)\bigr|>\delta\right\}.
\]
By the monotonicity of logarithmic capacity and~\eqref{S-eq:proof-Phi-capacity},
we obtain~\eqref{S-eq:h-capacity}.
\end{proof}

\begin{proof}[\normalfont\bfseries Proof of Theorem~\ref{S-thm:finite-time}]
Fix $x_0\in U\setminus\{x^\ast\}$ and $L\in(0,T_{\max}(x_0))$.

\proofstep{1}{Single-valuedness, holomorphy and boundedness on a bounded sectorial domain}
Since the maximal interval of existence is open and contains $[0,L]$,
the real trajectory $x(t;x_0)$ extends backward in time to $[-a_0,L]$ in $U$ for some $a_0>0$,
so that $y(r):=x(r-a_0;x_0)$ is a real solution on $[0,L+a_0]$ starting from $x_-:=x(-a_0;x_0)\in U$.
Consider the rotated system~\eqref{S-eq:rotated-system} with initial condition $x_-$,
whose solution at $\phi=0$ is $\xi(r,0)=y(r)$ on $[0,L+a_0]$.
By Lemma~\ref{S-prop:smooth-dependence} with $k=2$, there exists $\theta_0\in(0,\pi/2)$
such that the solution $\xi(r,\phi)$ is defined and jointly $C^2$ on an open neighborhood of $[0,L+a_0]\times[-\theta_0,\theta_0]$,
with compact image $\mathcal K_L:=\xi\bigl([0,L+a_0]\times[-\theta_0,\theta_0]\bigr)\Subset\Omega$.
By the same polar Cauchy--Riemann argument as in Lemma~\ref{S-lem:sector},
defining $X(-a_0+re^{\imag\phi}):=\xi(r,\phi)$ on the bounded truncated sector
\[
    S_{a_0,\theta_0,L+a_0}
    :=S_{a_0,\theta_0}\cap B_{L+a_0}(-a_0)
    =\bigl\{-a_0+re^{\imag\phi}:0<r<L+a_0,\ |\phi|<\theta_0\bigr\}
\]
yields a bounded, single-valued holomorphic extension $X:S_{a_0,\theta_0,L+a_0}\to\Omega$
of $x(t;x_0)$ for $t\in[0,L)$, with $\sup_{t\in S_{a_0,\theta_0,L+a_0}}\|X(t)\|\le\max_{z\in\mathcal K_L}\|z\|<\infty$.

Choose $p_0>\pi/\theta_0$ and fix $a\in(0,a_0]$ and $p\ge p_0$.
For any $s=-a+re^{\imag\phi}$ with $r>0$ and $|\phi|\le\pi/p<\theta_0<\pi/2$,
its image under the Möbius transformation $t:=Ls/(L+a+s)$ satisfies
\[
    t+a=\frac{(L+a)re^{\imag\phi}}{L+re^{\imag\phi}}.
\]
Since $L,r>0$, $0<a\le a_0$, and $|\phi|\le\pi/p<\theta_0<\pi/2$,
this directly yields $0<|t+a|<L+a$ and $|\operatorname{Arg}(t+a)|\le|\phi|\le\pi/p<\theta_0$,
and hence $t\in S_{a_0,\theta_0,L+a_0}$.
Consequently, $T_{a,p}^{(L)}$ maps $D$ biholomorphically into $S_{a_0,\theta_0,L+a_0}$,
and its boundary values $t_\pm^{(L)}(u):=Lt_\pm(u)/(L+a+t_\pm(u))$ along $\Gamma_1=(1,\infty)$,
with $t_\pm(u)$ given by~\eqref{S-eq:time-boundary}, also lie in $S_{a_0,\theta_0,L+a_0}$.
Therefore, the complexified squared distance
\[
    \Phi_{a,p}^{(L)}(\tau)
    :=\Bigl(X\bigl(T_{a,p}^{(L)}(\tau)\bigr)-x^\ast\Bigr)^\T
      M\Bigl(X\bigl(T_{a,p}^{(L)}(\tau)\bigr)-x^\ast\Bigr),
    \qquad \tau\in D,
\]
is single-valued, holomorphic, and bounded in $D$, satisfies $\Phi_{a,p}^{(L)}(\tau)=-1/h_{a,p}^{(L)}(\tau)>0$ on $[0,1)$,
and extends holomorphically across $\Gamma_1$ from both half-planes.

\proofstep{2}{Verification of Stahl's convergence theorem and conclusion}
Let $R_n:=[n/n]_{\Phi_{a,p}^{(L)}}$ denote the diagonal Padé approximant of $\Phi_{a,p}^{(L)}$ at $\tau=0$.
If $\Phi_{a,p}^{(L)}$ is constant in $D$, then $R_n\equiv\Phi_{a,p}^{(L)}$ for all $n\ge0$ by Definition~\ref{S-def:pade}.
If $\Phi_{a,p}^{(L)}$ is non-constant in $D$, then by the same argument as in Steps~2 and~3 of the proof of Theorem~\ref{S-thm:main},
$D$ and $\Phi_{a,p}^{(L)}$ satisfy all assumptions of \hyperlink{thm:stahl-origin}{Stahl's convergence theorem}.
In either case, $R_n$ converges in capacity to $\Phi_{a,p}^{(L)}$ in $D$.
Since $h_{a,p}^{(L)}=-1/\Phi_{a,p}^{(L)}$ and $\Phi_{a,p}^{(L)}>0$ on $[0,1-\sigma]$, repeating Step~4 of the proof of Theorem~\ref{S-thm:main}
yields~\eqref{S-eq:h-finite-capacity}.
\end{proof}

\clearpage
\section*{Supplementary Note 2\\Computational details of RAPID}
\addcontentsline{toc}{section}{Supplementary Note 2. Computational details of RAPID}
\setcounter{section}{1}
\refstepcounter{section}\label{S-note:algorithm}
\setcounter{subsection}{0}
This note gives the computational details of Riemann-Analytic Padé Inference of Dynamics (RAPID).

\paragraph*{Matrix $M$.}
The matrix $M$ in the attraction indicator, equation~\eqref{eq:indicator} of the main text, is constant for each model.
Any symmetric positive-definite $M$ makes the squared distance $\Phi=-1/h=(x-x^\ast)^\T M(x-x^\ast)$ vanish exactly when $x\to x^\ast$, so the choice of $M$ affects only how $h$ evolves on the way to this limit.
By default, $M$ solves the linear equation
\begin{equation}
A^\T M+MA=-R,
\label{S-eq:lyapunov-metric}
\end{equation}
where $A=\partial f/\partial x|_{x^\ast}$ and $R=\operatorname{diag}(r_1,\dots,r_d)$ is positive definite.
Because $A$ is Hurwitz, the solution is unique and positive definite.
Along the linearized dynamics $\dot x=A(x-x^\ast)$, $\Phi$ then changes at the rate $\dot\Phi=-(x-x^\ast)^\T R(x-x^\ast)<0$, so $h$ decreases monotonically toward $-\infty$ in the final approach to $x^\ast$.
The weights $r_i=\bigl(s_i\max(1,|A_{ii}|)\bigr)^{-2}$, with $s_i=\max(1,|x_i^\ast|)$, rescale each state variable by its magnitude and its diagonal relaxation rate, so that no component dominates the distance.

\paragraph*{Recurrences for Taylor coefficients.}
The Taylor series method in the Methods of the main text evaluates the Taylor coefficients of $f$ along the trajectory operation by operation.
For an operation $z$ whose operands $u$ and $v$ have known Taylor coefficients, the coefficients of $z$ follow, for $k\ge1$, from
\begin{equation}
\begin{aligned}
&z=u\pm v: &&z_k=u_k\pm v_k,\\
&z=uv: &&z_k=\sum_{l=0}^{k}u_l\,v_{k-l},\\
&z=u/v: &&z_k=\frac{1}{v_0}\Bigl(u_k-\sum_{l=0}^{k-1}z_l\,v_{k-l}\Bigr),\\
&z=\mathrm{e}^{u}: &&z_k=\frac{1}{k}\sum_{l=1}^{k}l\,u_l\,z_{k-l},\\
&z=\ln u: &&z_k=\frac{1}{u_0}\Bigl(u_k-\frac{1}{k}\sum_{l=1}^{k-1}l\,z_l\,u_{k-l}\Bigr),\\
&z=u^{\alpha}: &&z_k=\frac{1}{k\,u_0}\sum_{l=1}^{k}\bigl(\alpha l-k+l\bigr)\,u_l\,z_{k-l},\\
&s=\sin u,\ c=\cos u: &&s_k=\frac{1}{k}\sum_{l=1}^{k}l\,u_l\,c_{k-l},\qquad c_k=\frac{-1}{k}\sum_{l=1}^{k}l\,u_l\,s_{k-l},
\end{aligned}
\label{S-eq:taylor-rules}
\end{equation}
with starting values obtained by applying each operation to $u_0$ and $v_0$.
The rules for elementary functions follow, for $z=\psi(u)$, from $z'=\psi'(u)\,u'$ by comparing the coefficients of order $k-1$: $z=\mathrm{e}^{u}$ satisfies $z'=u'z$, $z=\ln u$ satisfies $uz'=u'$, $z=u^{\alpha}$ satisfies $uz'=\alpha zu'$, and the pair $s=\sin u$, $c=\cos u$ satisfies $s'=cu'$ and $c'=-su'$.
Equation~\eqref{S-eq:taylor-rules} lists representative rules.
Other elementary functions that occur in the models, such as $z=\tanh u$ with $z'=(1-z^2)\,u'$, follow from the same principle.

\paragraph*{Working precision.}
High-order Padé approximants extend the region of analytic continuation by resolving small differences between many Taylor coefficients, and rounding errors in the coefficients would mask these differences.
The numerical precision therefore has to grow with the order.
RAPID computes the coefficients and evaluates the approximants in multiple-precision floating-point arithmetic, with a working precision that is set for each model and increases with the Padé order.

\paragraph*{Pseudocode.}
Algorithm~\ref{S-alg:rapid} lists the steps by which RAPID classifies one initial state, using equation~\eqref{S-eq:lyapunov-metric} and the equations of the Methods of the main text.

\begin{algorithm}[!ht]
\caption{RAPID classification of one initial state.}\label{S-alg:rapid}
\begin{algorithmic}[1]
\Require vector field $f$, designated equilibrium $x^\ast$, threshold $h_{\mathrm{th}}$, Padé orders $n_1<n_2$, initial state $x_0$
\Ensure label $\ell\in\{\text{attracted},\ \text{not attracted},\ \text{unresolved}\}$
\Statex \textit{Offline, once per model}
\State compute $M$ by equation~\eqref{S-eq:lyapunov-metric}
\State unroll recursion~\eqref{eq:taylor-recursion} to order $N=2n_2$ into a fixed sequence of arithmetic operations on $x_0$
\State tabulate $C_{kj}$, $1\le j\le k\le N$, by equation~\eqref{eq:transform-table}
\Statex \textit{Online, for each initial state}
\State evaluate the elementary functions of $f$ at $x_0$ \Comment{Computation of Taylor coefficients}
\For{$k=0,\dots,N-1$}
    \State $x_{k+1}\gets[f(x)]_k/(k+1)$, with $[f(x)]_k$ by equation~\eqref{S-eq:taylor-rules}
\EndFor
\State compute $\Phi_0,\dots,\Phi_{N}$ by equation~\eqref{eq:phi-coefficients}
\State compute $\varphi_0,\dots,\varphi_{N}$ by equation~\eqref{eq:composition}
\State compute $\alpha_1,\dots,\alpha_{N}$ by equation~\eqref{eq:qd} \Comment{Computation of Padé approximants}
\For{$k=1,\dots,N$}
    \State update $\mathcal{A}_k$ and $\mathcal{B}_k$ at $\tau$ by equation~\eqref{eq:wallis}
\EndFor
\State $H_n\gets-\mathcal{B}_{2n}/\mathcal{A}_{2n}$ for $n\in\{n_1,n_2\}$ by equation~\eqref{eq:pade-reciprocity}
\If{$H_{n_1}$ and $H_{n_2}$ are both defined and finite} \Comment{Classification}
    \If{$H_{n_1}<h_{\mathrm{th}}$ \textbf{and} $H_{n_2}<h_{\mathrm{th}}$}
        \State \Return attracted
    \Else
        \State \Return not attracted
    \EndIf
\EndIf
\State \Return unresolved
\end{algorithmic}
\end{algorithm}

\clearpage
\section*{Supplementary Note 3\\Results for each benchmark model}
\addcontentsline{toc}{section}{Supplementary Note 3. Results for each benchmark model}
\setcounter{section}{2}
\refstepcounter{section}\label{S-note:benchmarks}
\setcounter{subsection}{0}

This note reports the results of RAPID on 75 dynamical models: 33 chaotic systems, 28 models from seven application
domains and 14 complex network systems of up to 279 dimensions.
Sections~\ref{S-sec:typical}--\ref{S-sec:network-results} give the results for the representative systems of Fig.~\ref{fig:typical}, the chaotic systems of Fig.~\ref{fig:chaotic_systems}, the cross-domain models of Fig.~\ref{fig:interdisciplinary_systems} and the complex network systems of Fig.~\ref{fig:complex_network_systems} of the main text, and Section~\ref{S-sec:runtime} gives the protocol of the runtime comparison in Fig.~\ref{fig:method_comparison}.
Over the full state spaces of all 75 models, RAPID reaches a mean accuracy of 96.9\% relative to numerical integration.
For each model, initial states are drawn independently and uniformly over the region listed with the
model in Supplementary Note~\ref{S-note:models}.
In Supplementary Tables~\ref{S-tab:typical-results}--\ref{S-tab:runtime}, $d$ is the state dimension, $N$ is the number of initial states labeled by numerical integration, and TP, TN, FN and FP are the numbers of true positives, true negatives, false negatives and false positives.
Accuracy is $(\mathrm{TP}+\mathrm{TN})/N$.

\subsection{Representative systems}\label{S-sec:typical}
The three models of Fig.~\ref{fig:typical} of the main text, the nonlinear oscillator, the Lorenz system and the
magnetohydrodynamic (MHD) amplitude equations, are evaluated on uniform grids of initial states covering
the plotted regions, and Supplementary Table~\ref{S-tab:typical-results} lists the results for each system. For the Lorenz system the grid
lies on the plane $x=y$. Their equations, parameters, designated equilibria and grids are given in
Section~\ref{S-sec:models-typical}.

\begin{table}[!htbp]
\centering
\normalsize
\caption{Classification results of RAPID for three representative systems.}
\label{S-tab:typical-results}
\begin{tabular}{@{}lrlrrrrrr@{}}
\toprule
Model & $d$ & Grid & $N$ & TP & TN & FN & FP & Accuracy (\%)\\
\midrule
Nonlinear oscillator & 2 & $201\times145$ & 29145 & 4598 & 24061 & 486 & 0 & 98.33\\
Lorenz ($x=y$ plane) & 3 & $121\times161$ & 19481 & 1283 & 18150 & 27 & 21 & 99.75\\
MHD amplitude equations & 2 & $161\times161$ & 25921 & 6068 & 19786 & 28 & 39 & 99.74\\
\bottomrule
\end{tabular}
\end{table}

\subsection{Chaotic systems}\label{S-sec:chaos-results}\label{S-note:chaos}
The 33 chaotic systems are evaluated with 10{,}000 initial states each.
Over all 330{,}000 initial states, RAPID reaches an accuracy of 97.4\%, and Supplementary Table~\ref{S-tab:chaotic-results} lists the results for each system.
Systems marked with an asterisk appear in Fig.~\ref{fig:chaotic_systems} of the main text.

\begin{table}[!htbp]
\centering
\normalsize
\caption{Classification results of RAPID for 33 chaotic systems.}
\label{S-tab:chaotic-results}
\begin{tabular}{@{}lrrrrrrr@{}}
\toprule
System & $d$ & $N$ & TP & TN & FN & FP & Accuracy (\%)\\
\midrule
Aizawa & 3 & 10000 & 4367 & 5170 & 227 & 236 & 95.37\\
Arneodo$^\ast$ & 3 & 10000 & 6753 & 3138 & 79 & 30 & 98.91\\
Bouali-2 & 3 & 10000 & 4298 & 4796 & 891 & 15 & 90.94\\
Burke--Shaw & 3 & 10000 & 8652 & 1164 & 112 & 72 & 98.16\\
Coullet$^\ast$ & 3 & 10000 & 2931 & 7045 & 24 & 0 & 99.76\\
Coupled Lorenz & 6 & 10000 & 6498 & 2874 & 615 & 13 & 93.72\\
Dadras & 3 & 10000 & 7618 & 2295 & 51 & 36 & 99.13\\
Dequan Li & 3 & 10000 & 8317 & 1623 & 44 & 16 & 99.40\\
Finance & 3 & 10000 & 5801 & 4193 & 4 & 2 & 99.94\\
Four-Wing & 4 & 10000 & 6705 & 2355 & 924 & 16 & 90.60\\
Genesio--Tesi$^\ast$ & 3 & 10000 & 3052 & 6947 & 1 & 0 & 99.99\\
Hadley & 3 & 10000 & 4600 & 5394 & 6 & 0 & 99.94\\
Liu--Chen (modified) & 3 & 10000 & 3112 & 6660 & 193 & 35 & 97.72\\
Lorenz & 3 & 10000 & 5343 & 4653 & 2 & 2 & 99.96\\
Lorenz-Mod-1 & 3 & 10000 & 5652 & 3206 & 429 & 713 & 88.58\\
Lorenz-Mod-2 & 3 & 10000 & 8140 & 1697 & 24 & 139 & 98.37\\
Lorenz--Stenflo & 4 & 10000 & 4029 & 5863 & 10 & 98 & 98.92\\
L\"u & 3 & 10000 & 5151 & 4844 & 2 & 3 & 99.95\\
L\"u--Chen--Cheng & 3 & 10000 & 7365 & 1877 & 454 & 304 & 92.42\\
Moore--Spiegel & 3 & 10000 & 8575 & 1238 & 181 & 6 & 98.13\\
Newton--Leipnik & 3 & 10000 & 4752 & 4982 & 266 & 0 & 97.34\\
Qi & 4 & 10000 & 5029 & 4871 & 82 & 18 & 99.00\\
Qi--Chen & 3 & 10000 & 6360 & 3598 & 40 & 2 & 99.58\\
Rayleigh--B\'enard & 3 & 10000 & 7559 & 1660 & 411 & 370 & 92.19\\
R\"ossler & 3 & 10000 & 8074 & 1760 & 36 & 130 & 98.34\\
Rucklidge & 3 & 10000 & 5765 & 4234 & 0 & 1 & 99.99\\
Shimizu--Morioka & 3 & 10000 & 5900 & 4087 & 13 & 0 & 99.87\\
Thomas & 3 & 10000 & 7194 & 2745 & 59 & 2 & 99.39\\
TSUCS & 3 & 10000 & 5567 & 4141 & 282 & 10 & 97.08\\
Wang & 3 & 10000 & 4744 & 5238 & 18 & 0 & 99.82\\
Wang--Sun$^\ast$ & 3 & 10000 & 4146 & 5822 & 30 & 2 & 99.68\\
Yu--Wang & 3 & 10000 & 6453 & 2918 & 604 & 25 & 93.71\\
Zhou--Chen & 3 & 10000 & 3465 & 6486 & 45 & 4 & 99.51\\
\midrule
All systems & --- & 330000 & 191967 & 129574 & 6159 & 2300 & 97.44\\
\bottomrule
\end{tabular}

\end{table}

\subsection{Cross-domain models}\label{S-sec:domain-results}\label{S-note:domain}
The 28 models of Fig.~\ref{fig:interdisciplinary_systems} of the main text come from chemistry, aerospace, robotics, epidemiology, economics, neuroscience
and social science and are evaluated with 20{,}000 initial states each.
Over all 560{,}000 initial states, RAPID reaches an accuracy of 97.3\%, and Supplementary Table~\ref{S-tab:domain-results} lists the results for each model.

\begin{table}[!htbp]
\centering
\normalsize
\setlength{\tabcolsep}{5.5pt}
\caption{Classification results of RAPID for 28 cross-domain models.}
\label{S-tab:domain-results}
\begin{tabular}{@{}rlrrrrrrr@{}}
\toprule
No. & Model & $d$ & $N$ & TP & TN & FN & FP & Accuracy (\%)\\
\midrule
\addlinespace[2pt]
\multicolumn{9}{@{}l}{\textit{Chemistry}}\\
1 & Schl\"ogl & 1 & 20000 & 10050 & 9950 & 0 & 0 & 100.00\\
2 & Nonisothermal CSTR & 2 & 20000 & 5779 & 13497 & 432 & 292 & 96.38\\
3 & Oregonator & 2 & 20000 & 6122 & 12640 & 720 & 518 & 93.81\\
\addlinespace[2pt]
\multicolumn{9}{@{}l}{\textit{Aerospace}}\\
4 & Spacecraft attitude & 6 & 20000 & 9220 & 10437 & 169 & 174 & 98.28\\
5 & Pitch--plunge aeroelastic section & 8 & 20000 & 10169 & 9460 & 102 & 269 & 98.14\\
6 & F-18 aircraft (low-$\alpha$ branch) & 8 & 20000 & 6216 & 12237 & 1509 & 38 & 92.27\\
\addlinespace[2pt]
\multicolumn{9}{@{}l}{\textit{Robotics}}\\
7 & Swarm cross-inhibition & 2 & 20000 & 10991 & 8986 & 23 & 0 & 99.89\\
8 & Nonreciprocal rotor chain & 20 & 20000 & 10035 & 9933 & 29 & 3 & 99.84\\
9 & Continuum robot  & 6 & 20000 & 7898 & 9664 & 1961 & 477 & 87.81\\
\addlinespace[2pt]
\multicolumn{9}{@{}l}{\textit{Epidemiology}}\\
10 & Simplicial contagion & 1 & 20000 & 9969 & 10028 & 3 & 0 & 99.98\\
11 & Vaccination with backward bifurcation & 3 & 20000 & 9162 & 10832 & 2 & 4 & 99.97\\
12 & HIV post-treatment control & 5 & 20000 & 10046 & 9926 & 28 & 0 & 99.86\\
13 & HCV--interferon signaling & 16 & 20000 & 10467 & 9422 & 102 & 9 & 99.44\\
14 & HIV quasispecies with macrophages & 11 & 20000 & 9099 & 10394 & 246 & 261 & 97.47\\
15 & SVLIARS vaccination & 6 & 20000 & 7941 & 11296 & 638 & 125 & 96.19\\
\addlinespace[2pt]
\multicolumn{9}{@{}l}{\textit{Economics}}\\
16 & Poverty--disease trap & 3 & 20000 & 12038 & 7937 & 15 & 10 & 99.88\\
17 & Inventory--debt growth & 5 & 20000 & 9692 & 9671 & 269 & 368 & 96.81\\
18 & Poverty--resource--pest trap & 5 & 20000 & 9800 & 9220 & 390 & 590 & 95.10\\
\addlinespace[2pt]
\multicolumn{9}{@{}l}{\textit{Neuroscience}}\\
19 & Morris--Lecar & 2 & 20000 & 9912 & 10088 & 0 & 0 & 100.00\\
20 & Wilson--Cowan & 2 & 20000 & 10041 & 9954 & 5 & 0 & 99.97\\
21 & FitzHugh--Nagumo & 2 & 20000 & 9829 & 10137 & 30 & 4 & 99.83\\
22 & Synaptic tagging and PKM$\zeta$ (Smolen) & 23 & 20000 & 11617 & 8058 & 72 & 253 & 98.38\\
23 & Wendling--Chauvel neural mass & 10 & 20000 & 11406 & 7666 & 421 & 507 & 95.36\\
24 & CaMKII--PP1 switch & 15 & 20000 & 9023 & 9488 & 1412 & 77 & 92.56\\
\addlinespace[2pt]
\multicolumn{9}{@{}l}{\textit{Social science}}\\
25 & Environmental feedback game (fast) & 2 & 20000 & 8386 & 11605 & 9 & 0 & 99.95\\
26 & Environmental feedback game (cycle) & 2 & 20000 & 8462 & 11522 & 2 & 14 & 99.92\\
27 & Learning in a two-player game & 10 & 20000 & 7794 & 11035 & 681 & 490 & 94.14\\
28 & Language dynamics (universal grammar) & 9 & 20000 & 8184 & 10400 & 367 & 1049 & 92.92\\
\midrule
\multicolumn{3}{@{}l}{All models} & 560000 & 259348 & 285483 & 9637 & 5532 & 97.29\\
\bottomrule
\end{tabular}

\end{table}

\clearpage
\subsection{Complex network systems}\label{S-sec:network-results}\label{S-note:network}
Figure~\ref{fig:complex_network_systems} of the main text shows two-dimensional slices of the basins of the complex network systems.
Here the 14 networks are evaluated over their full state spaces, with 20{,}000 initial states each and every state coordinate varied at once.
Over all 280{,}000 initial states, RAPID reaches an accuracy of 94.7\%, and Supplementary Table~\ref{S-tab:network-results} lists the results for each network.

\begin{table}[!htbp]
\centering
\normalsize
\caption{Classification results of RAPID for the complex network systems.}
\label{S-tab:network-results}
\begin{tabular}{@{}r>{\raggedright\arraybackslash}p{0.38\linewidth}rrrrrrr@{}}
\toprule
No. & Model & $d$ & $N$ & TP & TN & FN & FP & Accuracy (\%)\\
\midrule
1 & Heterogeneous cellular network & 20 & 20000 & 8694 & 11265 & 31 & 10 & 99.80\\
2 & Homogeneous cellular network & 20 & 20000 & 11300 & 8611 & 7 & 82 & 99.56\\
3 & Homogeneous neuronal network & 20 & 20000 & 9509 & 10343 & 64 & 84 & 99.26\\
4 & Heterogeneous neuronal network & 20 & 20000 & 8164 & 10793 & 960 & 83 & 94.79\\
5 & Gene-regulatory network & 100 & 20000 & 11058 & 8799 & 14 & 129 & 99.28\\
6 & Wilson--Cowan network & 279 & 20000 & 10515 & 9260 & 101 & 124 & 98.88\\
7 & Competitive Lotka--Volterra network & 100 & 20000 & 8546 & 7725 & 2853 & 876 & 81.36\\
8 & Mutualistic population network & 100 & 20000 & 7932 & 8241 & 3525 & 302 & 80.86\\
9 & New England 39-bus power network, lossless simplified model & 18 & 20000 & 10593 & 8401 & 308 & 698 & 94.97\\
10 & New England 39-bus power network, lossy simplified model & 18 & 20000 & 9153 & 9759 & 436 & 652 & 94.56\\
11 & New England 39-bus power network, detailed model & 79 & 20000 & 10115 & 8796 & 525 & 564 & 94.56\\
12 & WSCC 9-bus power network, lossless simplified model & 5 & 20000 & 10936 & 8785 & 169 & 110 & 98.61\\
13 & WSCC 9-bus power network, lossy simplified model & 5 & 20000 & 10759 & 8481 & 164 & 596 & 96.20\\
14 & WSCC 9-bus power network, detailed model & 23 & 20000 & 10404 & 8235 & 622 & 739 & 93.19\\
\bottomrule
\end{tabular}

\end{table}

\subsection{Runtime comparison}\label{S-sec:runtime}
Figure~\ref{fig:method_comparison} of the main text compares the computation time of RAPID with that of four numerical integrators on the complex network systems of Section~\ref{S-sec:network-results}.
Here 50 initial states per model are taken from their sampling, the lossless and lossy variants of each simplified power-network model are pooled, and all computations run on one NVIDIA GeForce RTX 4090 D GPU.
The four integrators run in double precision with $\mathrm{rtol}=\mathrm{atol}=10^{-6}$ or $10^{-9}$, an initial step of $10^{-4}$, no upper bound on the step size and no limit on the number of evaluations of $f$.
Each initial state is submitted alone, after a discarded warm-up series of at least eight calls and one second.
The reported time is the GPU computation time, that is, the Taylor-coefficient computation and Pad\'e evaluation for RAPID and the numerical integration for each integrator.
The reported times are means over the initial states of each model.
The speedup divides the mean time of the fastest integrator at each tolerance by the mean RAPID time.
The peak GPU memory is the largest amount of device memory that RAPID allocates for one initial state.
Supplementary Table~\ref{S-tab:runtime} lists the mean computation times of RAPID and of every integrator for each model.

\begin{table}[!htbp]
\centering
\normalsize
\setlength{\tabcolsep}{5pt}
\caption{Mean computation time per initial state (ms) of RAPID and the four integrators.}
\label{S-tab:runtime}
\begin{tabular}{@{}>{\raggedright\arraybackslash}p{0.2\linewidth}rrrcrrrrr@{}}
\toprule
Model & $d$ & $N$ & RAPID & Tolerance & RK45 & RK23 & DOP853 & TR-BDF2 & Speedup ($\times$)\\
\midrule
\multirow{2}{=}{Heterogeneous cellular network} & \multirow{2}{*}{20} & \multirow{2}{*}{50} & \multirow{2}{*}{2.12} & $10^{-6}$ & 6.05 & 7.97 & 12.8 & 34.2 & 2.9\\
 &  &  &  & $10^{-9}$ & 15.4 & 65.6 & 20.0 & 283 & 7.3\\
\addlinespace
\multirow{2}{=}{Homogeneous cellular network} & \multirow{2}{*}{20} & \multirow{2}{*}{50} & \multirow{2}{*}{1.56} & $10^{-6}$ & 2.45 & 3.68 & 2.66 & 19.2 & 1.6\\
 &  &  &  & $10^{-9}$ & 6.41 & 30.8 & 4.39 & 152 & 2.8\\
\addlinespace
\multirow{2}{=}{Homogeneous neuronal network} & \multirow{2}{*}{20} & \multirow{2}{*}{50} & \multirow{2}{*}{3.93} & $10^{-6}$ & 4.67 & 8.46 & 5.88 & 40.0 & 1.2\\
 &  &  &  & $10^{-9}$ & 12.8 & 73.9 & 10.5 & 334 & 2.7\\
\addlinespace
\multirow{2}{=}{Heterogeneous neuronal network} & \multirow{2}{*}{20} & \multirow{2}{*}{50} & \multirow{2}{*}{2.22} & $10^{-6}$ & 14.0 & 23.3 & 27.2 & 92.8 & 6.3\\
 &  &  &  & $10^{-9}$ & 38.3 & 202 & 47.0 & 793 & 17\\
\addlinespace
\multirow{2}{=}{Gene-regulatory network} & \multirow{2}{*}{100} & \multirow{2}{*}{50} & \multirow{2}{*}{0.979} & $10^{-6}$ & 35.8 & 52.8 & 41.5 & 393 & 37\\
 &  &  &  & $10^{-9}$ & 84.9 & 441 & 65.3 & 3{,}140 & 67\\
\addlinespace
\multirow{2}{=}{Wilson--Cowan network} & \multirow{2}{*}{279} & \multirow{2}{*}{50} & \multirow{2}{*}{52.0} & $10^{-6}$ & 204 & 301 & 256 & 5{,}290 & 3.9\\
 &  &  &  & $10^{-9}$ & 508 & 2{,}530 & 425 & 44{,}500 & 8.2\\
\addlinespace
\multirow{2}{=}{Competitive Lotka--Volterra network} & \multirow{2}{*}{100} & \multirow{2}{*}{50} & \multirow{2}{*}{53.2} & $10^{-6}$ & 3{,}150 & 2{,}030 & 3{,}060 & 301 & 5.7\\
 &  &  &  & $10^{-9}$ & 3{,}160 & 1{,}800 & 3{,}070 & 2{,}250 & 34\\
\addlinespace
\multirow{2}{=}{Mutualistic population network} & \multirow{2}{*}{100} & \multirow{2}{*}{50} & \multirow{2}{*}{164} & $10^{-6}$ & 2{,}580 & 1{,}560 & 2{,}390 & 614 & 3.7\\
 &  &  &  & $10^{-9}$ & 2{,}660 & 2{,}030 & 2{,}450 & 4{,}780 & 12\\
\addlinespace
\multirow{2}{=}{New England 39-bus, simplified} & \multirow{2}{*}{18} & \multirow{2}{*}{100} & \multirow{2}{*}{4.94} & $10^{-6}$ & 38.9 & 109 & 66.8 & 476 & 7.9\\
 &  &  &  & $10^{-9}$ & 137 & 1{,}090 & 144 & 4{,}310 & 28\\
\addlinespace
\multirow{2}{=}{New England 39-bus, detailed} & \multirow{2}{*}{79} & \multirow{2}{*}{50} & \multirow{2}{*}{12.5} & $10^{-6}$ & 919 & 573 & 951 & 1{,}580 & 46\\
 &  &  &  & $10^{-9}$ & 1{,}280 & 2{,}090 & 1{,}450 & 14{,}100 & 102\\
\addlinespace
\multirow{2}{=}{WSCC 9-bus, simplified} & \multirow{2}{*}{5} & \multirow{2}{*}{100} & \multirow{2}{*}{1.24} & $10^{-6}$ & 11.3 & 18.5 & 10.6 & 60.6 & 8.6\\
 &  &  &  & $10^{-9}$ & 35.7 & 166 & 22.8 & 527 & 18\\
\addlinespace
\multirow{2}{=}{WSCC 9-bus, detailed} & \multirow{2}{*}{23} & \multirow{2}{*}{50} & \multirow{2}{*}{2.69} & $10^{-6}$ & 1{,}270 & 1{,}430 & 2{,}180 & 204 & 76\\
 &  &  &  & $10^{-9}$ & 1{,}420 & 1{,}810 & 2{,}460 & 1{,}790 & 529\\
\bottomrule
\end{tabular}
\end{table}

\clearpage
\section*{Supplementary Note 4\\Equations of each benchmark model}
\addcontentsline{toc}{section}{Supplementary Note 4. Equations of each benchmark model}
\setcounter{section}{3}
\refstepcounter{section}\label{S-note:models}
\setcounter{subsection}{0}
This note gives the equations, parameters, designated equilibria and initial-state regions of the
benchmark models of Supplementary Note~\ref{S-note:benchmarks}, in the order of its results tables.

\subsection{Representative systems}\label{S-sec:models-typical}
The three representative systems are those of Fig.~\ref{fig:typical} of the main text.

{\small
\setlength{\tabcolsep}{4pt}
\begin{longtable}{@{}>{\raggedright\arraybackslash}p{0.14\linewidth}>{\raggedright\arraybackslash}p{0.49\linewidth}>{\raggedright\arraybackslash}p{0.33\linewidth}@{}}
\toprule
Model & Equations & Parameters, $x^\ast$ and initial states\\
\midrule
\endfirsthead
\multicolumn{3}{@{}l}{\normalsize\textit{Representative systems (continued)}}\\
\toprule
Model & Equations & Parameters, $x^\ast$ and initial states\\
\midrule
\endhead
\bottomrule
\multicolumn{3}{@{}p{\linewidth}@{}}{Coordinates of $x^\ast$ marked with $\approx$ are rounded to four decimal places, and all parameter values are exact. Initial states form uniform grids in absolute coordinates, including both end points of each interval.}
\endlastfoot
\endfoot
Nonlinear oscillator\newline $d=2$ &
  State $x_1$, $x_2$.\newline $\begin{aligned}[t] \dot x_1 &= \dot u+s_{12}\dot v \\ \dot x_2 &= s_{21}\dot u+\dot v \\ \dot u &= v-\gamma V'(w) \\ \dot v &= -V'(w)-\gamma v \end{aligned}$\newline where $u=\bigl(x_1-s_{12}(x_2-c)\bigr)/(1-s_{12}s_{21})$, $v=(x_2-c-s_{21}x_1)/(1-s_{12}s_{21})$, $w=u-u_s$, $V(w)=kw^2(w^2/4-w/30-9/20)$, $H=v^2/2+V(w)$, $\gamma=S\gamma_R+(1-S)\gamma_L$, $S=\bigl(1+\tanh(\kappa_sw)\bigr)/2$, $\gamma_R=g_R\tanh(\kappa_RH)$ and $\gamma_L=g_L\tanh\bigl(\kappa_L(H-H_{\mathrm{lc}})\bigr)\tanh\bigl(\kappa_o(H_o-H)\bigr)$. &
  $s_{12}=0.12$, $s_{21}=0.08$, $c=-0.012$, $u_s=-0.28$, $k=1.65$, $\kappa_s=3.2$, $g_R=-0.26$, $\kappa_R=3.5$, $g_L=0.24$, $\kappa_L=4.5$, $H_{\mathrm{lc}}=-0.205$, $\kappa_o=4$, $H_o=0$\newline $x^\ast=(0.72,\,0.0456)$\newline $201\times145$ grid on $[-1.95,1.65]\times[-1.28,1.28]$\\
\midrule
Lorenz~\cite{Lorenz1963}\newline $d=3$ &
  State $x$, $y$, $z$.\newline $\begin{aligned}[t] \dot x &= \sigma(y-x) \\ \dot y &= x(\rho-z)-y \\ \dot z &= xy-\beta z \end{aligned}$ &
  $\sigma=10$, $\rho=24.4$, $\beta=8/3$\newline $x^\ast=(\sqrt{62.4},\,\sqrt{62.4},\,23.4)\approx(7.8994,\,7.8994,\,23.4)$\newline $121\times161$ grid on the plane $x=y$ with $x\in[-30,30]$, $z\in[-20,60]$\\
\midrule
MHD amplitude equations~\cite{Fong1999}\newline $d=2$ &
  Single-mode reduction of linearly stable, nonlinearly explosive magnetohydrodynamic dynamics. State $A$, $B$.\newline $\begin{aligned}[t] \dot A &= B \\ \dot B &= -\nu B-\omega^2A+cA^2 \end{aligned}$ &
  $\nu=1$, $\omega^2=1$, $c=1$\newline $x^\ast=(0,\,0)$\newline $161\times161$ grid on $[-3,5]\times[-10,5]$\\
\end{longtable}
}

\subsection{Chaotic systems}\label{S-sec:models-chaos}
The 33 chaotic systems use the state $(x,y,z)^\T$, extended to
$(x,y,z,w)^\T$ for the Four-Wing, Lorenz--Stenflo and Qi systems and to $(x,y,z,u,v,w)^\T$ for the
coupled Lorenz system.

{\small
\setlength{\tabcolsep}{4pt}
\begin{longtable}{@{}>{\raggedright\arraybackslash}p{0.14\linewidth}>{\raggedright\arraybackslash}p{0.49\linewidth}>{\raggedright\arraybackslash}p{0.33\linewidth}@{}}
\toprule
Model & Equations & Parameters, $x^\ast$ and initial states\\
\midrule
\endfirsthead
\multicolumn{3}{@{}l}{\normalsize\textit{Chaotic systems (continued)}}\\
\toprule
Model & Equations & Parameters, $x^\ast$ and initial states\\
\midrule
\endhead
\bottomrule
\multicolumn{3}{@{}p{\linewidth}@{}}{Coordinates of $x^\ast$ marked with $\approx$ are rounded to four decimal places, and all parameter values are exact. Initial-state boxes are given as offsets $x_0-x^\ast$ from the designated equilibrium or, for Aizawa, in absolute coordinates.}
\endlastfoot
\endfoot
Aizawa~\cite{Langford1984}\newline $d=3$ &
  $\begin{aligned}[t] \dot x &= (z-\beta)x-\delta y \\ \dot y &= \delta x+(z-\beta)y \\ \dot z &= \gamma+az-\tfrac{1}{3}z^3-(x^2+y^2)(1+\eta z)+\xi zx^3 \end{aligned}$ &
  $a=1$, $\beta=0.7$, $\delta=3.5$, $\eta=0.25$, $\gamma=0.6$, $\xi=0.1$\newline $x^\ast\approx(0,\,0,\,-1.2481)$\newline $x_0\in[0,16]\times[-10,10]\times[0,16]$\\
\midrule
Arneodo~\cite{Coullet1979}\newline $d=3$ &
  $\begin{aligned}[t] \dot x &= y \\ \dot y &= z \\ \dot z &= -ax-by-z+dx^3 \end{aligned}$ &
  $a=0.5$, $b=2$, $d=-1$\newline $x^\ast=(0,\,0,\,0)$\newline $x_0-x^\ast\in[-2,2]^3$\\
\midrule
Bouali-2~\cite{Bouali2012}\newline $d=3$ &
  $\begin{aligned}[t] \dot x &= x(4-y)+az \\ \dot y &= -y(1-x^2) \\ \dot z &= -x(1.5-\eta z)-0.05z \end{aligned}$ &
  $a=-10$, $\eta=-5$\newline $x^\ast\approx(1,\,6.9703,\,-0.297)$\newline $x_0-x^\ast\in[-3,5]^3$\\
\midrule
Burke--Shaw~\cite{Shaw1981}\newline $d=3$ &
  $\begin{aligned}[t] \dot x &= -\eta(x+y) \\ \dot y &= -y-\eta xz \\ \dot z &= \eta xy+v \end{aligned}$ &
  $\eta=0.2$, $v=20$\newline $x^\ast=(-10,\,10,\,5)$\newline $x_0-x^\ast\in[-10,15]^3$\\
\midrule
Coullet~\cite{Coullet1979}\newline $d=3$ &
  $\begin{aligned}[t] \dot x &= y \\ \dot y &= z \\ \dot z &= ax+by+cz+dx^3 \end{aligned}$ &
  $a=-2$, $b=-5$, $c=-2$, $d=2$\newline $x^\ast=(0,\,0,\,0)$\newline $x_0-x^\ast\in[-3,3]\times[-3,3]\times[-3,2]$\\
\midrule
Coupled Lorenz~\cite{Dana2008}\newline $d=6$ &
  $\begin{aligned}[t] \dot x &= \sigma(y-x) \\ \dot y &= r_1x-ey-xz \\ \dot z &= xy-bz \\ \dot u &= \sigma(v-u)+c_2(x-u) \\ \dot v &= r_2u-ev-uw \\ \dot w &= uv-bw \end{aligned}$ &
  $b=2$, $c_2=1.15$, $e=2$, $\sigma=4$, $r_1=4$, $r_2=4.1$\newline $x^\ast\approx(2,\,2,\,2,\,2.0385,\,2.0496,\,2.0891)$\newline $x_0-x^\ast\in[-6,6]^6$\\
\end{longtable}
}

\subsection{Cross-domain models}\label{S-sec:models-domain}
The 28 cross-domain models are numbered as in Supplementary Table~\ref{S-tab:domain-results}.

{\small
\setlength{\tabcolsep}{4pt}
\begin{longtable}{@{}>{\raggedright\arraybackslash}p{0.14\linewidth}>{\raggedright\arraybackslash}p{0.49\linewidth}>{\raggedright\arraybackslash}p{0.33\linewidth}@{}}
\toprule
Model & Equations & Parameters, $x^\ast$ and initial states\\
\midrule
\endfirsthead
\multicolumn{3}{@{}l}{\normalsize\textit{Cross-domain models (continued)}}\\
\toprule
Model & Equations & Parameters, $x^\ast$ and initial states\\
\midrule
\endhead
\bottomrule
\multicolumn{3}{@{}p{\linewidth}@{}}{Coordinates of $x^\ast$ and interval end points marked with $\approx$ or given to four significant digits are rounded, and parameter values are exact unless marked with $\approx$. Initial states are 20{,}000 uniform random points in the listed region, given in absolute coordinates. Sampled states that violate a listed constraint are discarded and redrawn.}
\endlastfoot
\endfoot
1.~Schl\"ogl~\cite{Schlogl1972}\newline $d=1$ &
  State $x$.\newline $\begin{aligned}[t] \dot x &= k_0-k_1x+k_2x^2-k_3x^3 \end{aligned}$ &
  $k_0=6$, $k_1=11$, $k_2=6$, $k_3=1$\newline $x^\ast=(1)$\newline $x_0\in[0.5,1.9]$ or $x_0\in[2.1,3.4]$\\
\midrule
2.~Non\-isothermal CSTR~\cite{Uppal1974}\newline $d=2$ &
  State $C$, $T$.\newline $\begin{aligned}[t] \dot C &= \tfrac{F}{V}(C_f-C)-k_0e^{-T_a/T}C \\ \dot T &= \tfrac{F}{V}(T_f-T)+\tfrac{(-\Delta H)}{\rho c_p}k_0e^{-T_a/T}C+\tfrac{UA}{V\rho c_p}(T_c-T) \end{aligned}$ &
  $F=0.005$, $V=0.1$, $\rho=1000$, $c_p=0.239$, $(-\Delta H)=50000$, $T_a=8750$, $k_0=7.2\times10^{10}$, $UA=1.195$, $C_f=1$, $T_f=300$, $T_c=250$\newline $x^\ast\approx(0.9694,\allowbreak 278.2)$\newline $x_0\in[0,30]\times[1\times10^{-6},450]$\\
\midrule
3.~Oregonator~\cite{TysonFife1980}\newline $d=2$ &
  State $x$, $z$.\newline $\begin{aligned}[t] \varepsilon\dot x &= x(1-x)-fz\,\frac{x-q}{x+q} \\ \dot z &= x-z \end{aligned}$ &
  $\varepsilon=0.04$, $q=0.0008$, $f=0.52$\newline $x^\ast\approx(0.4817,\allowbreak 0.4817)$\newline $x_0\in[0.38,0.58]\times[0.44,0.51]$\\
\end{longtable}
}

\subsection{Complex network systems}\label{S-sec:models-network}
The 14 complex network systems are numbered as in Supplementary Table~\ref{S-tab:network-results}.

{\small
\setlength{\tabcolsep}{4pt}
\begin{longtable}{@{}>{\raggedright\arraybackslash}p{0.14\linewidth}>{\raggedright\arraybackslash}p{0.49\linewidth}>{\raggedright\arraybackslash}p{0.33\linewidth}@{}}
\toprule
Model & Equations & Parameters, $x^\ast$ and initial states\\
\midrule
\endfirsthead
\multicolumn{3}{@{}l}{\normalsize\textit{Complex network systems (continued)}}\\
\toprule
Model & Equations & Parameters, $x^\ast$ and initial states\\
\midrule
\endhead
\bottomrule
\multicolumn{3}{@{}p{\linewidth}@{}}{Values marked with $\approx$ or given to four significant digits are rounded, and parameter values are exact unless marked with $\approx$. Power-grid quantities are per unit on the stated base unless a unit is given. Initial states are 20{,}000 uniform random points in the listed region.}
\endlastfoot
\endfoot
1.~Heterogeneous cellular network~\cite{Sanhedrai2022}\newline $d=20$ &
  State $x_1,\dots,x_{20}$.\newline $\begin{aligned}[t] \dot x_i &= -Bx_i+\omega\,\frac{E}{W}\sum_{j\in\mathcal N(i)}w_{ij}\,\frac{x_j^2}{1+x_j^2}\\ &\qquad (i=1,\dots,20) \end{aligned}$\newline where $\mathcal N(i)$ are the neighbors of node $i$ in an undirected weighted graph with $E=35$ edges and integer weights $w_{ij}$, and $W=\sum_{\text{edges}}w_{ij}=35165$. &
  $B=1$, $\omega=0.7$\newline $x^\ast=0$ (low-activity state)\newline $x_0\in[0,0.8]^{20}$\\
\midrule
2.~Homogeneous cellular network~\cite{Sanhedrai2022}\newline $d=20$ &
  State $x_1,\dots,x_{20}$.\newline $\begin{aligned}[t] \dot x_i &= -Bx_i+\omega\sum_{j\in\mathcal N(i)}\frac{x_j^2}{1+x_j^2}\\ &\qquad (i=1,\dots,20) \end{aligned}$\newline where $\mathcal N(i)=\{i\pm1,i\pm2\}\pmod{20}$ (regular ring of degree 4). &
  $B=1$, $\omega=0.7$\newline $x^\ast=0$ (low-activity state)\newline $x_0\in[0,0.72]^{20}$\\
\midrule
3.~Homogeneous neuronal network~\cite{Sanhedrai2022}\newline $d=20$ &
  State $x_1,\dots,x_{20}$.\newline $\begin{aligned}[t] \dot x_i &= -Bx_i+\omega\sum_{j\in\mathcal N(i)}\frac{1}{1+e^{\mu-\delta x_j}}\\ &\qquad (i=1,\dots,20) \end{aligned}$\newline where $\mathcal N(i)=\{i\pm1,i\pm2,i\pm3\}\pmod{20}$ (regular ring of degree 6). &
  $B=1$, $\omega=3.8$, $\mu=10$, $\delta=1$\newline $x^\ast=c\,(1,\dots,1)$ with $c\approx0.001036$ (low-activity state)\newline $x_0\in[0,16]^{20}$\\
\end{longtable}
}

\clearpage

\phantomsection

\end{document}